\documentclass[11pt,a4paper]{article}
\usepackage[margin=25mm,footskip=12mm]{geometry}
\usepackage[T1]{fontenc}

\pdfmapfile{=ps2pk35.map}

\usepackage{amsmath,amssymb,amsthm,mathtools,booktabs,array,longtable,graphicx}
\usepackage{placeins}
\usepackage[authoryear,round]{natbib}
\usepackage[unicode,hidelinks,bookmarksnumbered]{hyperref}
\hypersetup{pdftitle={Survival analysis with nonrandomly missing censoring times},
pdfauthor={Takahiro Hoshino, Taisuke Otsu and Tomoki Toyabe},
pdfsubject={Survival analysis with selectively recorded censoring times}}
\renewcommand{\Pr}{\operatorname{pr}}

\newtheorem{theorem}{Theorem}
\newtheorem{proposition}{Proposition}
\newtheorem{lemma}{Lemma}
\newtheorem{corollary}{Corollary}
\renewenvironment{abstract}{\par\vspace{10pt}\begin{center}\sffamily\bfseries Abstract\end{center}\noindent\ignorespaces}{\par}
\newenvironment{keywords}{\par\medskip\noindent\begin{minipage}{\linewidth}\raggedright\small\textbf{Keywords}\par\ignorespaces}{\par\end{minipage}\par}
\begin{document}
\pdfbookmark[0]{Main paper}{mainpaper}
\begin{center}
\vspace*{0.85cm}
{\fontsize{25}{29}\selectfont\bfseries Survival analysis with nonrandomly\\ missing censoring times\par}
\vspace{11pt}
{\large\bfseries Takahiro Hoshino}\par
Faculty of Economics, Keio University (\href{mailto:hoshino@econ.keio.ac.jp}{hoshino@econ.keio.ac.jp})\par\vspace{6pt}
{\large\bfseries Taisuke Otsu}\par
Department of Economics, London School of Economics and Political Science\par\vspace{6pt}
{\large\bfseries Tomoki Toyabe}\par
Faculty of Economics, Kanazawa Gakuin University
\end{center}
\begin{abstract}
Investigators have excluded patients known to be alive or imputed follow-up for recurrence-free patients when censoring times were missing. To address this problem, which arises in several public clinical cohorts, we develop a new likelihood for estimating survival when censoring times of participants without an observed event may be missing not at random. We use the recorded times and the number missing, allowing recording to depend on the time itself at fixed covariates. Under conditional independent censoring and support conditions, the event status of the full cohort and complete event--censoring pairs for all positives identify survival through the analysis endpoint without censoring times of negatives. Retaining times leaves the asymptotic variance bound unchanged at distributions where unrestricted recording can offset local changes in the censoring-time distribution among negatives. Under a correctly specified structured recording model, we characterize exactly which targets gain precision with estimated recording coefficients. In a two-time example, only the later-risk variance bound falls. In two simulations with 800 subjects and preferential recording of long follow-up, inverse probability weighting and multiple imputation have 1.96--2.48 times the proposed estimator's mean squared error for standardized risk. In the fitted Duke breast cancer model, retaining times lowers the variance bound proportionally more for recurrence risk than for the log hazard ratio comparing oestrogen receptor groups.
\end{abstract}
\clearpage

\section{Introduction}\label{b:intro}
In a United States registry study of suicide after cancer diagnosis, \citet{Hu2023} excluded 11\,109 patients recorded as alive because their survival time was missing. Two other registry analyses applied this exclusion \citep{Dores2025,Burus2026}. In an international study of diffuse-type tenosynovial giant-cell tumours, \citet{Mastboom2019} used multiple imputation to retain patients without recurrence at centres that had not recorded their follow-up time. How can we use event status and the available censoring times if recording depends on duration?

We found missing censoring times among negatives in nine public cohorts studying recurrence, mortality or intensive care unit (ICU) admission. In the five-year Duke breast cancer analysis, 191 of 807 patients without recorded recurrence lacked an exact follow-up end date \citep{Saha2018,Duke2021}. A dated recurrence-free assessment establishes follow-up at least to that date. In Tocantins, Brazil, 475 of 2\,141 patients without ICU admission by the end of day 60 after hospital admission lacked a hospital exit date (Supplementary Table~\ref{s:missing-c-examples-table}). Our likelihood includes the recording probability at each retained censoring time of negatives and integrates over missing times with their corresponding nonrecording probabilities.

Let $T$ denote event time, $C$ potential censoring time and $X$ the covariates. In a positive--negative cohort we observe $X$ and the event indicator $\Delta=1(T\le C)$ for everyone, where $1(\cdot)$ denotes the indicator function. We call individuals whose event is observed by the censoring time ($\Delta=1$) positives and those censored before the event ($\Delta=0$) negatives. Under conditional independent censoring and the support conditions in \S\ref{b:model}, complete event pairs identify both the censoring distribution in each stratum and the cumulative event-time distribution normalized to one at the analysis endpoint. The stratum's event fraction then determines the absolute scale, the probability that $T$ is at or before the endpoint. We can thus reconstruct the censoring-time distribution among negatives even if all their times are missing. For a candidate fitting the event records and cohort status, compatibility holds exactly when its probability of negatives equals or exceeds the probability of negatives with recorded $C$ in every measurable time set within each stratum. Both probabilities use the whole stratum as denominator. The density of the recorded measure relative to the reconstructed measure of negatives gives the effective recording probability among negatives given censoring time and covariates.

Our benchmark discards the censoring times of negatives and their recording indicators. With complete event pairs and no covariates, the benchmark uses the pairs and the number of negatives. Reversing time gives the known-total-size left-truncation likelihood of \citet{LiQin1998}. Our likelihood uses the selectively recorded times and the number missing even without covariates. We compare asymptotic variance bounds at the same distribution (\S\ref{b:estimation}). They coincide at distributions where unrestricted recording can offset local changes in the censoring-time distribution among negatives (\S\ref{b:variance-bounds}). In a regular, correctly specified structured recording model, a smooth scalar target gains precision exactly when varying the recording coefficients cannot reproduce the change in the additional records along the target's least favourable direction in the reduced experiment (Proposition~\ref{new:profile-information}). In a two-time example with all early events observed, we estimate a common recording probability. Retaining the times then leaves the early-risk bound unchanged and lowers the later-risk bound from $3/4$ to $41/96$. For a correctly specified continuous-time family, we also establish consistency and joint asymptotic inference for regression coefficients and standardized risks.

Earlier work treats distribution estimation and truncation probabilities under random truncation \citep{Woodroofe1985,HeYang1998}, retrospective ascertainment and right-truncated lags \citep{KalbfleischLawless1989,KalbfleischLawless1991}, and left truncation with right censoring and known initial sample size \citep{Shen2014}. \citet{QianBetensky2023} bound survival under dependent truncation. \citet{Wang2024Truncation} study covariate-induced dependent left truncation. In one design, \citet{HuLawless1996} obtain censoring times and covariates from a random sample of a prespecified fraction of negatives. \citet{HuLawlessSuzuki1998} use a censoring distribution known or estimable from supplementary data. Here we recover the censoring distribution from the cohort and identify the effective recording probability using the retained censoring times of negatives.

In some cohorts we have all event times and only some corresponding censoring times. If recording among positives depends only on censoring time and covariates and the recorded censoring times among positives have support up to the endpoint, we identify the relative event-time distribution from the retained pairs. Labelled pairs also identify this relative distribution under the positive--unlabelled assumptions of \citet[Supplementary Section~S7.1]{Toyabe2026}. Under the conditions in \S\ref{b:positive}, we divide the cumulative observed-event proportion in the whole stratum by the relative cumulative event probability. The limit from above at the lower endpoint of the event-time support gives the absolute scale. We count positives with missing censoring times in the numerator. Among positives, we also treat missingness at random with recording probabilities greater than zero.

In \S\ref{b:simulation} we compare five methods, including inverse probability weighting and multiple imputation that assume time-independent recording within observed strata. With recording odds 12 or 24 times as high for the longest follow-up as for the shortest in one stratum, the proposed estimator has the smallest mean squared error for both standardized risk and the log hazard ratio at each sample size. In these settings, with 800 subjects, weighting and imputation have 1.96--2.48 times the proposed estimator's mean squared error for standardized risk. In Duke, weighting, imputation and the proposed likelihood give similar five-year risk estimates. At the same fitted distribution, the ratio of the variance bound for the proposed likelihood to that for the benchmark is 0.62 for five-year recurrence risk and 0.90 for the log hazard ratio comparing oestrogen receptor groups. The benchmark underpredicts the number of long follow-ups among patients without recurrence, and the proposed fit underpredicts the number of short follow-ups among those with recurrence (\S\ref{b:application}).

\section{Observation model and identification}\label{b:model}
\subsection{Observed data likelihood}

At covariate value $x$, write $F_x(t)=\Pr(T\le t\mid X=x)$, $S_x=1-F_x$ and $G_x(c)=\Pr(C\le c\mid X=x)$. For each positive, we observe both times $T$ and $C$, with $T\le C$. Among negatives, $M=1$ if $C$ is recorded and $M=0$ otherwise. The observation on one individual is
\[
 O=(X,\Delta,\Delta T,\Delta C,(1-\Delta)M,(1-\Delta)MC).
\]
A coordinate multiplied by a zero indicator is a placeholder.

For $n$ independent and identically distributed observations $O_i$, $i=1,\ldots,n$, assume $T\perp C\mid X$. The effective recording probability is
\[
 \rho(c,x)=\Pr(M=1\mid\Delta=0,C=c,X=x).
\]
Missingness at random for $C$ among negatives given $X$ would mean that $\rho(c,x)$ does not depend on $c$. The original recording probability $m_0(t,c,x)=\Pr(M=1\mid\Delta=0,T=t,C=c,X=x)$ may depend on the unobserved event time. With $E$ denoting expectation, $\rho(c,x)=E\{m_0(T,c,x)\mid T>c,C=c,X=x\}$. Write $F=\{F_x\}_x$ and $G=\{G_x\}_x$. In this paper, we propose the following observed data likelihood conditional on the covariates.
\begin{align}
 L(F,G,\rho)
 &=\prod_{i:\Delta_i=1}dF_{X_i}(T_i)dG_{X_i}(C_i)
   \prod_{i:\Delta_i=0,M_i=1}S_{X_i}(C_i)\rho(C_i,X_i)dG_{X_i}(C_i)\notag\\
 &\quad\times\prod_{i:\Delta_i=0,M_i=0}
       \int S_{X_i}(c)\{1-\rho(c,X_i)\}\,dG_{X_i}(c).
 \label{b:likelihood}
\end{align}

The first factor comes from the event pairs, and the remaining factors account for the recorded censoring times of negatives and the number missing in each covariate stratum. To obtain the benchmark contribution $\Pr(T>C\mid X=x)$, we integrate the contribution for a negative with a recorded censoring time over that time and add the contribution for a negative with a missing time. The conditional measures $dF_x$ and $dG_x$ may have atoms, including one for censoring at a planned study end. Supplementary Table~\ref{s:scheme-table} compares the records used by the proposed and benchmark likelihoods with those observed under ordinary right censoring.

\subsection{Identification from event records and cohort status}

Let $\tau_x$ be the prespecified analysis endpoint at $X=x$. In addition to conditional independent censoring, assume the following for almost every $x$. (i) $F_x$ is continuous on $[0,\tau_x]$, with $F_x(0)=0$ and $F_x(\tau_x)>0$. (ii) $0<C\le\tau_x$ almost surely and the upper support endpoint of $G_x$ is $\tau_x$. (iii) $F_x(C)>0$ almost surely. By (iii), any set of censoring times with nonzero probability also has nonzero probability among positives. By (ii), their support therefore reaches $\tau_x$. Supplementary Section~\ref{v8:roster-support-examples} illustrates why condition (iii) and the cohort event probability matter. Define the cohort event probability, the relative event-time distribution and the censoring-time distribution among positives by
\[
 p_x=\Pr(\Delta=1\mid X=x),\quad
 R_x(t)=\frac{F_x(t)}{F_x(\tau_x)},\quad
 H_{+,x}(dc)=\Pr(C\in dc\mid\Delta=1,X=x).
\]

For $H_{+,x}$-almost every $c$, conditional independent censoring gives
\begin{equation}
 \Pr(T\le t\mid C=c,\Delta=1,X=x)=\frac{F_x(t)}{F_x(c)},\qquad 0\le t\le c.
 \label{b:truncated}
\end{equation}
At $c=\tau_x$ the conditional event-time distribution gives $R_x$ directly if $H_{+,x}$ has an atom at $\tau_x$. Otherwise, the conditional distributions in \eqref{b:truncated} identify $R_x$ on $[0,\tau_x]$ by continuity as $c$ approaches $\tau_x$.

\begin{theorem}\label{b:identification}
Under the preceding conditions, let $a_x=F_x(\tau_x)$ and $A_x=\int R_x(c)^{-1}dH_{+,x}(c)$. Then $0<p_x\le1$, $A_x=a_x/p_x<\infty$, $0<a_x\le1$, and
\begin{equation}
 a_x=F_x(\tau_x)=p_xA_x,\qquad
 F_x(t)=a_xR_x(t),\qquad
 dG_x(c)=\frac{dH_{+,x}(c)}{A_xR_x(c)}.
 \label{b:scale}
\end{equation}
The event pairs identify $R_x$ and $G_x$. Even if every censoring time among negatives is missing, the cohort event probability $p_x$ fixes the scale $a_x$, so that $F_x$ is identified on $[0,\tau_x]$.
\end{theorem}

Indeed, $p_xdH_{+,x}(c)=F_x(c)dG_x(c)$. Dividing by $R_x(c)$ and integrating gives $a_x=p_xA_x$. In a random cohort, we obtain $p_x$ from the distribution of event status given $X=x$. Under case--control sampling that preserves time distributions within status and covariate strata, we recover $p_x$ using known sampling weights or external calibration. With continuous covariates, one can estimate the conditional quantities by regression or smoothing. We give the derivation, plug-in estimators and influence functions in Supplementary Section~\ref{s:identification-proof}.

What restriction do the retained censoring times of negatives impose on a candidate $(F,G)$? For a measurable time set $B\subseteq(0,\tau_x]$, compare the observed mass of negatives with recorded $C$ with the candidate mass of all negatives in $B$. Both use the entire covariate stratum as denominator.
\[
 \nu_x(B)=\Pr(\Delta=0,M=1,C\in B\mid X=x),\qquad
 \mu_{F,G,x}(B)=\int_B S_x(c)\,dG_x(c).
\]

\begin{proposition}\label{b:compatibility}
A candidate $(F,G)$ that fits the event records and cohort status is compatible with the recording data of negatives if and only if, for almost every $x$,
\begin{equation}
 \nu_x(B)\le\mu_{F,G,x}(B)\quad\hbox{for every measurable }B\subseteq(0,\tau_x].
 \label{b:domination}
\end{equation}
A $[0,1]$-valued version of the Radon--Nikodym derivative $\rho(c,x)=(d\nu_x/d\mu_{F,G,x})(c)$ gives a compatible effective recording probability. The probability $\Pr(\Delta=0,M=0\mid X=x)$ is $\mu_{F,G,x}((0,\tau_x])-\nu_x((0,\tau_x])$.
\end{proposition}

For any compatible recording mechanism, $\nu_x(dc)=\rho(c,x)\mu_{F,G,x}(dc)$, which gives \eqref{b:domination}. Conversely, recording with the derivative in Proposition~\ref{b:compatibility} reproduces both the retained measure and the missing probability. Once $F$ and $G$ are identified, this determines $\rho$ $\mu_{F,G,x}$-almost everywhere without a parametric recording model. Different rules depending on future $T$ can yield the same $\rho$.

For a negative, a dated assessment may give a lower bound $L\le C$ even when the exact censoring time $C$ is missing. We set $L=0$ when no assessment is available. For measurable $B\subseteq[0,\tau_x]$, let $\lambda_x(B)=\Pr(\Delta=0,M=0,L\in B\mid X=x)$ be the observed mass of lower bounds among records with missing $C$. Extend $\mu_{F,G,x}$ and $\nu_x$ by zero at the origin and write $\kappa_x=\mu_{F,G,x}-\nu_x$ for their difference.

\begin{corollary}\label{b:lower-bound-compatibility}
Suppose the candidate fits the event records and cohort status and each recorded pair $(L,C)$ satisfies $L\le C$. Allow an unrestricted joint mechanism for assessment and recording among negatives. The candidate fits all the negative records if and only if, for almost every $x$, $\kappa_x$ is a nonnegative measure with the same total mass as $\lambda_x$ and
\[
 \lambda_x((t,\tau_x])\le \kappa_x((t,\tau_x])\qquad(0\le t\le\tau_x).
\]
\end{corollary}

The cohort status probability gives the mass equality. At each $t$, the candidate mass of negatives with $C>t$ must cover two disjoint groups, those with a recorded $C>t$ and those with missing $C$ but a lower bound $L>t$. For missing records with positive total mass, we construct a compatible joint distribution by pairing $L$ and $C$ at the same quantile of their respective distributions (Supplementary Section~\ref{s:compatibility-proof}).

\section{Likelihood estimation and information}\label{b:estimation}
\subsection{Profiling the proposed likelihood}
With complete event pairs, our proposed likelihood \eqref{b:likelihood} uses the recording indicator for every negative and the censoring time whenever it is recorded. We profile \eqref{b:likelihood} over the recording probabilities and compare the resulting profile likelihood with the benchmark likelihood \eqref{b:LQ}. For each individual, the reduced observation $Z$ contains $X$, $\Delta$ and, for a positive, the event records, including any indicator of whether an event pair is complete. For negatives the augmented observation $W$ also includes $(M,MC)$.
Fix a covariate stratum $x$ and suppress it in the notation. Suppose $T$ is continuous and $C$ has mass $g_j$ at $c_j$, $j=1,\ldots,J$. The mass of negatives at $c_j$ is $w_j=S(c_j)g_j$, with total $q=\sum_jw_j$. Let $z_j$ count negatives with recorded time $c_j$, $n_0$ those with missing times and $n_N=n_0+\sum_jz_j$. At fixed $(F,G)$, write $a_j=w_j\rho(c_j)$ for the recorded masses. The contribution of negatives to the proposed likelihood \eqref{b:likelihood} is then
\begin{equation}
 \prod_j a_j^{z_j}\left(q-\sum_ja_j\right)^{n_0},\qquad 0\le a_j\le w_j.
 \label{b:finiteprofile}
\end{equation}
If $q>0$, $n_0>0$ and $w_j>0$ whenever $z_j>0$, the maximizer satisfies
\begin{equation}
 \widehat a_j=\min(w_j,z_j/\lambda),\qquad
 \frac{n_0}{\lambda}+\sum_j\min(w_j,z_j/\lambda)=q,
 \label{b:threshold}
\end{equation}
where $\lambda$ is the unique positive root of the second equation. If $qz_j/n_N\le w_j$ for every $j$, then $\widehat a_j=qz_j/n_N$ and the profiled log likelihood equals the benchmark log likelihood plus $\sum_jz_j\log(z_j/n_N)+n_0\log(n_0/n_N)$, with $0\log0=0$. If any $qz_j/n_N>w_j$, the profiled value falls strictly below that sum. For nonatomic $C$, changing $\rho$ at the observed times leaves the missing-time integral in \eqref{b:likelihood} unchanged. We use fixed cells or a finite-dimensional recording model for sample estimation. Proposition~\ref{b:compatibility} allows any measurable recording probability. Supplementary Section~\ref{s:profile-likelihood} derives \eqref{b:threshold} for $n_0>0$ and gives the profile likelihood for a resample with all censoring times observed.

With complete event pairs, we discard the censoring times of negatives and their recording indicators in \eqref{b:likelihood} to obtain the benchmark likelihood $L_{\rm LQ}$ (LQ denotes Li and Qin),
\begin{equation}
 L_{\rm LQ}(F,G)=\prod_{i:\Delta_i=1}dF_{X_i}(T_i)dG_{X_i}(C_i)
       \prod_{i:\Delta_i=0}\left\{1-\int F_{X_i}(c)dG_{X_i}(c)\right\}.
 \label{b:LQ}
\end{equation}
Without covariates, summing the two recording patterns of negatives and integrating out $C$ gives
\[
 \int S(c)\rho(c)\,dG(c)+\int S(c)\{1-\rho(c)\}\,dG(c)
 =\int S(c)\,dG(c)=\Pr(T>C).
\]
With $T,C>0$, $(Y,A)=(1/T,1/C)$ gives $T\le C\iff Y\ge A$. The event pairs and the number of negatives ($Y<A$) then give the likelihood of \citet[\S4, equations (4.1)--(4.2)]{LiQin1998}, up to a parameter-independent factor. A design with $\rho\equiv0$ also yields \eqref{b:LQ}.

At the other extreme, a known design with $\rho\equiv1$ gives the factor $\prod_i dG_{X_i}(C_i)$ times the usual right-censoring likelihood
\[
 \prod_{i:\Delta_i=1}dF_{X_i}(T_i)\prod_{i:\Delta_i=0}S_{X_i}(C_i).
\]
For a resample with all censoring times observed, profiling an unrestricted recording model also yields the usual event estimator when the event, censoring and recording parameters are variation-independent.

\subsection{Likelihood inference in a continuous-time model}
\label{new:concrete-model}
Let $\vartheta$ collect the free coefficients below and $z(x)=(1,x^{\mathsf T})^{\mathsf T}$. Write $\mathsf T$ for transpose and $\partial$ for differentiation in the indicated parameter, with column gradients. Set
\begin{equation}\label{new:working-family}
 F_\vartheta(t\mid x)=1-\exp\{-\exp(z(x)^{\mathsf T}\beta)t^k\},\qquad
 dG_\vartheta(c\mid x)=\sum_{j=1}^J g_j(x;\gamma)\,dU_j(c).
\end{equation}
Here $\beta$ is the event-regression vector and $k>0$ the Weibull shape ($k=1$ gives the exponential model). The $J$ known components $U_j$ comprise uniform distributions on positive-length intervals partitioning $[c_L,\tau]$, $0\le c_L<\tau$, and an optional atom at $\tau$. Write $I_j$ for the component cells, with a separate cell for the atom. For $\gamma=(\gamma_j)_{j<J}$ the weights satisfy $\log\{g_j(x;\gamma)/g_J(x;\gamma)\}=z(x)^{\mathsf T}\gamma_j$, $j<J$. Among negatives, $\rho_\alpha(c,x)=\operatorname{expit}\{\alpha^{\mathsf T}r(c,x)\}$, with coefficients $\alpha$, known design vector $r$ and $\operatorname{expit}(u)=(1+e^{-u})^{-1}$. We call a model for the recording probability among negatives a structured recording model if it is indexed by a finite-dimensional vector of unknown coefficients.

All event times among positives are observed. If their censoring times can be missing, $M_+=1$ indicates a recorded $C$. Replace $\Delta C$ in $O$ by $(\Delta M_+,\Delta M_+ C)$. For a known design vector $v$ and coefficients $\xi$, model $e_\xi(t,c,x)=\Pr(M_+=1\mid\Delta=1,T=t,C=c,X=x)$ by
\begin{equation}\label{new:positive-models}
 e_\xi(t,c,x)=\operatorname{expit}\{\xi^{\mathsf T}v(c,x)\},\quad\hbox{or}\quad
 e_\xi(t,c,x)=\operatorname{expit}\{\xi^{\mathsf T}v(t,x)\}.
\end{equation}
The first model allows recording to depend on $C$ while preserving the law of $T$ among positives at fixed $(C,X)$. The second gives missingness at random (MAR) given $(T,X)$ among positives. For sensitivity analysis use $e_{\xi,\delta}(t,c,x)=\operatorname{expit}\{\xi^{\mathsf T}v(t,x)+\delta q(c,x)\}$ with a known bounded function $q$ and a specified $\delta$. At fixed $\delta\ne0$ we include the recording factor for positives in the likelihood and estimate $\xi$ jointly. When $\delta=0$, the factor is a function only of observed $(M_+,T,X)$ and its own coefficients, so estimation of $(F,G)$ can proceed with the factor omitted, provided these coefficients are variation-independent of $(\beta,k,\gamma,\alpha)$. We leave fixed coordinates out of $\vartheta=(\beta,k,\gamma,\xi,\alpha)$. In the setting with complete positive pairs, $\xi$ and $M_+$ are omitted. We denote the observed data density conditional on $X$ by $p_\vartheta$ and the truth by $\vartheta_0$.

\begin{theorem}[Joint likelihood inference]\label{new:verified-inference}
Suppose the observations are independent and identically distributed, $T\perp C\mid X$, and the model is correctly specified, including the fixed-$\delta$ extension if used. Assume bounded covariate support, positive definite $E\{z(X)z(X)^{\mathsf T}\}$, fixed $J$, and a compact coefficient space with $\vartheta_0$ interior in its free coordinates and $k$ bounded away from zero. The recording designs are bounded with no nonzero linear combination vanishing almost surely under the corresponding law, $(C,X)\mid\Delta=0$ for $r$, and $(C,X)\mid\Delta=1$ or $(T,X)\mid\Delta=1$ for $v$, as applicable. Under these conditions, $\vartheta$ is identified by the observed law and has positive definite Fisher information $I$. If an estimator $\widehat\vartheta$ either achieves the global maximum of the observed data log likelihood or has a total log likelihood below that maximum by $o_p(1)$ (a gap converging to zero in probability), then it is consistent and satisfies
\begin{equation}\label{new:verified-clt}
 \sqrt n(\widehat\vartheta-\vartheta_0)
 =n^{-1/2}\sum_{i=1}^n I^{-1}s(O_i)+o_p(1),\qquad
 s(O)=\left.\partial_\vartheta\log p_\vartheta(O)\right|_{\vartheta=\vartheta_0}.
\end{equation}
The Fisher information is given by $I=E\{s(O)s(O)^{\mathsf T}\}$. The negative average log-likelihood Hessian $H$ and mean score outer product $B$, evaluated at $\widehat\vartheta$, consistently estimate $I$, and $H^{-1}BH^{-1}/n$ estimates the covariance of $\widehat\vartheta$. A bootstrap based on resampling whole individuals and refitting all coefficients is consistent for smooth finite-dimensional targets. The requirement on the total deficit for an approximate refit is convergence to zero in conditional probability, in probability over the original sample.
\end{theorem}

Under MAR among positives the result for $(\beta,k,\gamma,\alpha)$ holds for any $\pi(t,x)=\Pr(M_+=1\mid\Delta=1,T=t,X=x)\ge\epsilon>0$. The score for $\pi$ is orthogonal to the score for these coefficients, so we may omit the recording factor for positives without modelling $\pi$.

Examples of recording designs are $r(c,x)=(1,c,x^{\mathsf T})^{\mathsf T}$ and interactions $1(c\in I_j)z(x)$ with redundant columns removed. The proof identifies $(\beta,k)$ from a truncated Weibull density, $G$ from the event-time subdistribution $\Pr(T\le t,\Delta=1\mid X=x)$, and recording probabilities from the recorded subdistributions. At fixed $\delta$, a selection-odds identity first recovers the conditional law of $C$ given $(T,\Delta=1,X)$; with the event-time subdistribution, it gives the joint subdistribution $\Pr(T\in dt,C\in dc,\Delta=1\mid X=x)$. Supplementary Section~\ref{new:supp-verified} verifies the regularity conditions. Recording among negatives may depend on future $T$ if its effective probability given $(C,X,\Delta=0)$ has the stated form.

For the population-standardized event risk $\Psi_t=E\{F_{\vartheta_0}(t\mid X)\}$, the estimator $n^{-1}\sum_iF_{\widehat\vartheta}(t\mid X_i)$ has influence function
\begin{equation}\label{new:verified-standardization}
 \phi_t(O)=F_{\vartheta_0}(t\mid X)-\Psi_t+
 d_t^{\mathsf T}I^{-1}s(O),\qquad
 d_t=E\left\{\left.\partial_\vartheta F_\vartheta(t\mid X)\right|_{\vartheta=\vartheta_0}\right\}.
\end{equation}
The centred first term accounts for estimating the covariate distribution and the second for fitting the coefficients. They are orthogonal since $E\{s(O)\mid X\}=0$. We obtain joint inference for coefficients and risks at finitely many fixed times. Section~\ref{b:positive} gives a separate empirical fixed-time calibration.

Consider complete event pairs in the binary-covariate exponential model with continuous histogram censoring and no assessments. For $\rho_\alpha(c,x)=\operatorname{expit}(\alpha_0+\alpha_Cc+\alpha_Xx)$, allow unrestricted $\alpha$ with finite true value and compact event and censoring coefficient spaces. Total log-likelihood deficits of $o_p(n)$ give consistency and tightness, and $o_p(1)$ gives the score expansion and covariance estimation.

With finitely many covariate strata and complete event pairs, we also allow unrestricted censoring coefficients and a bounded nuisance ridge multiplier on the total log-likelihood scale. Supplementary Sections~\ref{fix:supp-unbounded} and~\ref{s:finiteX-unbounded} give the proofs for the two models, respectively. We establish identification for the assessment model of Table~\ref{b:recording-comparison} at the simulation law (Supplementary Section~\ref{s:recording-comparison}).

\subsection{Precision gains with estimated recording probabilities}
\label{new:unknown-recording-information}
For the same target at a common underlying distribution, we compare the asymptotic variance bounds for the $\sqrt n$-scaled estimation errors of regular estimators based on $Z$ or $W$. Let $\theta$ collect their shared coefficients for events, censoring and any fitted positive-recording model, and let $\alpha$ govern recording among negatives. Factor the augmented density as $p_\theta(Z)K_{\theta,\alpha}(W\mid Z)$, with reduced score $s_Z=\partial_\theta\log p_\theta(Z)$ and conditional scores $u_a=\partial_a\log K_{\theta,\alpha}(W\mid Z)$, $a\in\{\theta,\alpha\}$. Write $I_Z=E(s_Zs_Z^{\mathsf T})$ and $J_{ab}=E(u_a u_b^{\mathsf T})$ for $a,b\in\{\theta,\alpha\}$. Assume $I_Z$ and $J_{\alpha\alpha}$ are positive definite.

\begin{proposition}[Estimated recording mechanism]\label{new:profile-information}
With the unknown $\alpha$ profiled out, the information for $\theta$ in this regular model is
\begin{equation}\label{new:profile-information-formula}
 I_{\mathrm{prof}}=I_Z+D,\qquad
 D=J_{\theta\theta}-J_{\theta\alpha}J_{\alpha\alpha}^{-1}J_{\alpha\theta}\succeq0.
\end{equation}
The symbol $\succeq0$ indicates positive semidefiniteness, and the increment $D$ is the covariance of the residual after subtracting the projection onto the score for $\alpha$ from the conditional score for $\theta$. The variance bound for a smooth scalar target $h(\theta)$ with gradient $d$ at the truth decreases strictly if and only if $D^{1/2}I_Z^{-1}d\ne0$, with $D^{1/2}$ denoting the symmetric nonnegative square root. The bounds coincide when the variance of the residual score along $I_Z^{-1}d$ is zero. If $\alpha$ is known, we have the full increment $D=J_{\theta\theta}$.
\end{proposition}

Supplementary Section~\ref{new:supp-information} gives the proof. For the standardized risk in \eqref{new:verified-standardization}, estimating the covariate distribution adds the same variance to both bounds. In the logistic recording model without assessments, write $b_\theta(c,x)$ for the $\theta$-score of $C$ given $(\Delta=0,X=x)$. Put $v_h=I_Z^{-1}d$, the least favourable direction for $h$ in the reduced experiment. The bounds agree exactly when a single vector $a$ satisfies
\[
 v_h^{\mathsf T}b_\theta(c,x)=\{1-\rho_\alpha(c,x)\}\,a^{\mathsf T}r(c,x)
\]
almost everywhere among negatives with recorded $C$. In that case changing the recording coefficients reproduces the local change in the recorded-time distribution along the target direction (Supplementary Section~\ref{s:recording-score-criterion}).

For example, take independent $T$ and $C$ without covariates. Let $T$ be uniform within $(0,1)$, $(2,3)$ and $(4,5)$ with unknown masses $a,b,1-a-b$, and let $C$ equal 2 or 4 with unknown probabilities $g,1-g$. Compare early risk $F(1)=a$ and later risk $F(3)=a+b$ at $(a,b,g)=(0.2,0.3,0.4)$. All early events are observed, so the $\sqrt n$-scale variance bound for $F(1)$ is $4/25$ in either experiment. Events in $(2,3)$ are observed only at $C=4$. With true recording probability $1/2$ at each time among negatives, retaining times and estimating a common recording probability lowers the bound for $F(3)$ from $3/4$ to $41/96$, whereas estimating two recording probabilities gives $3/4$. With true recording probabilities $1/2,2/3$ at times 2 and 4, fixing their odds ratio at 2 and estimating the logit intercept gives $1851/4496$ for $F(3)$, compared with $3/4$ for two free recording probabilities at this same law (Supplementary Section~\ref{s:two-time-information}).

\subsection{Variance bounds under unrestricted and known recording}\label{b:variance-bounds}
At a common law, let $\varphi_Z(Z)$ and $\varphi_W(W)$ be the efficient influence functions of the same pathwise differentiable finite-dimensional target. Their variance bounds are $V_j=E(\varphi_j\varphi_j^{\mathsf T})$, $j\in\{Z,W\}$. Since $W$ contains $Z$, we can project $\varphi_Z(Z)$ onto the closed tangent space $\mathcal T_W$ of the augmented model. With $\Pi_{\mathcal T_W}$ denoting this orthogonal projection,
\begin{equation}
 \varphi_W=\Pi_{\mathcal T_W}\{\varphi_Z(Z)\},\qquad
 V_Z-V_W
 =E\{(\varphi_Z-\varphi_W)(\varphi_Z-\varphi_W)^{\mathsf T}\}\succeq0.
 \label{b:informationorder}
\end{equation}
A contrast has a strictly smaller variance bound exactly when the corresponding projection residual has positive variance.

For strata with $p_x<1$, let $H_{0,x}$ denote the law of $C$ among negatives and $H_{0,u,x}$ its value along a path through $u=0$. Suppose the true unrestricted recording probability satisfies $0\le\rho\le1-\epsilon$ almost everywhere among negatives for some $\epsilon>0$. Assume that paths with $H_{0,u,x}$ equivalent to $H_{0,x}$ and $dH_{0,u,x}/dH_{0,x}\to1$ uniformly over their $(c,x)$ support approximate the reduced tangent directions. For sufficiently small $|u|$ we may set
\[
 \rho_u(c,x)=\rho(c,x)\frac{dH_{0,x}}{dH_{0,u,x}}(c).
\]
This choice keeps $\rho_u\,dH_{0,u,x}=\rho\,dH_{0,x}$ and the conditional probability of a missing time fixed. The additional records then contribute zero score along these paths, so $\varphi_W=\varphi_Z$. The inequality in Proposition~\ref{b:compatibility} can still restrict candidate laws globally or bind at a boundary. Supplementary Section~\ref{s:projection-proof} gives the tangent-space argument, including fixed-support atoms.

For known $\rho$, write $I_W$ and $I_Z$ for the information from $W$ and $Z$ about a finite-dimensional parameter $\zeta$ of $(F,G)$. Among negatives at $x$, let $H_{0,\zeta}(dc\mid x)$ be the law of $C$, $b_\zeta(c,x)$ its score, and $\eta_\zeta(x)=\int\rho(c,x)\,dH_{0,\zeta}(c\mid x)$. Set $m_\zeta(x)=\int\rho(c,x)b_\zeta(c,x)\,dH_{0,\zeta}(c\mid x)$ and $p_X=\Pr(\Delta=1\mid X)$. Assume a regular model with finite information and $0<\eta_\zeta(X)<1$ almost surely among negatives. Taking the contribution to be zero where $p_X=1$, we obtain
\begin{equation}
 \begin{aligned}
 I_W-I_Z
 &=E\Bigg[(1-p_X)\Bigg\{\int \rho(c,X)b_\zeta(c,X)b_\zeta(c,X)^{\mathsf T}\,dH_{0,\zeta}(c\mid X)\\
 &\hspace{5em}+\frac{m_\zeta(X)m_\zeta(X)^{\mathsf T}}{1-\eta_\zeta(X)}\Bigg\}\Bigg]\succeq0.
 \end{aligned}
 \label{b:knowninformation}
\end{equation}
The integral is the contribution from recorded times and the second term is from missing times. Supplementary Section~\ref{s:information-proof} compares the variance bounds for the reduced and augmented observations under known, structured and unrestricted recording.

\section{Censoring times missing among positives}\label{b:positive}

For every individual with an event ($\Delta=1$), we observe $T$. Let $M_+=1$ if that individual's $C$ is recorded and 0 otherwise. Work conditionally on $X=x$ and write $F=F_x$, $\tau=\tau_x$ and $\eta_+(c)=\eta_+(c,x)$. Assume $T\perp C\mid X$ and that $F$ is continuous on $[0,\tau]$ with $F(0)=0$. Suppose $0<C\le\tau$ and $F(C)>0$ almost surely. Among positives, assume
\begin{equation}
 \Pr(M_+=1\mid\Delta=1,T=t,C=c,X=x)=\eta_+(c),\qquad t\le c,
 \label{b:positivecondition}
\end{equation}
where recording may depend on $C$ but is constant across event times at fixed $(C,X)$.

Assume $\Pr(\Delta=1,M_+=1\mid X=x)>0$ and that the distribution of $C$ given $\Delta=1$ and $M_+=1$ has upper support endpoint $\tau$. For almost every $c$ under this distribution, conditioning the recorded pairs on $C=c$ cancels $\eta_+(c)$ and gives \eqref{b:truncated}. Taking $c$ to $\tau$, or conditioning at an endpoint atom, identifies $R(t)=F(t)/a$ on $[0,\tau]$, where $a=F(\tau)>0$.

We obtain $B(t)=\Pr(\Delta=1,T\le t\mid X=x)$ from all positives, including those with missing $C$. It is the fraction of the whole stratum with an observed event by $t$. Write $c_*=\inf\{t\in[0,\tau]:R(t)>0\}$ for the lower endpoint of the event-time support and $Q(u)=\Pr(C\ge u\mid X=x)$.

\begin{theorem}\label{b:positivescale}
Under these conditions, for $0\le t\le\tau$,
\begin{equation}
 B(t)=a\int_{(c_*,t]}Q(u)\,dR(u),\qquad
 a=\lim_{t\downarrow c_*:\,R(t)>0}\frac{B(t)}{R(t)}
   =\sup_{\substack{t\in[0,\tau]\\R(t)>0}}\frac{B(t)}{R(t)}.
 \label{b:leftscale}
\end{equation}
The integral is zero for $t\le c_*$. Using the observable $B$ and $R$, we thus recover $a$ and $F=aR$ on $[0,\tau]$ with both recording mechanisms unknown.
\end{theorem}

Continuity and $F(C)>0$ give $\Pr(C>c_*\mid X=x)=1$. Thus $aQ(t)\le B(t)/R(t)\le a$ wherever $R(t)>0$, and $Q(t)\to1$ as $t\downarrow c_*$. In Supplementary Section~\ref{v8:all-positive-times}, two models with $F(t)=at$ on $[0,1]$ agree on cohort status, recording indicators and recorded pairs. Both have $C\ge1/2$, so $B(t)=at$ for $0<t<1/2$. Retaining $T$ when $C$ is missing distinguishes $a=0.4$ from $a=0.5$ through $B(1/4)=0.100$ and $0.125$, respectively.

Suppose the study design guarantees $C\ge c_0>c_*$ almost surely. Fix a time $s\le c_0$ with $R(s)>0$. We observe every event by $s$, and the equality $B(s)=F(s)$ gives a calibration at a fixed time. Let $\varphi_B(s),\varphi_R(s),\varphi_R(t)$ be the influence functions of jointly asymptotically linear estimators of $B(s),R(s),R(t)$. For $a$ and $F(t)$ the corresponding influence functions satisfy
\begin{equation}
 a=\frac{B(s)}{R(s)},\qquad
 \varphi_a=\frac{\varphi_B(s)-a\varphi_R(s)}{R(s)},\qquad
 \varphi_F(t)=R(t)\varphi_a+a\varphi_R(t).
 \label{b:earlyIF}
\end{equation}

For an empirical estimator of $R$, consider a stratum with $\Pr(X=x)>0$ and $\Pr(\Delta=1,M_+=1,C=\tau\mid X=x)>0$. Use the empirical distribution of $T$ among these endpoint pairs. Resample whole individuals and reestimate $B$ and $R$ in the stratum to retain their covariance in \eqref{b:earlyIF} (Supplementary Section~\ref{s:positive-early-calibration}).

Writing $M_{+,i}$ for the recording indicator of positive $i$, multiply the factors for negatives in \eqref{b:likelihood} by the event contribution under \eqref{b:positivecondition},
\begin{equation}\begin{aligned}&
 \prod_{i:\Delta_i=1,M_{+,i}=1}dF_{X_i}(T_i)\eta_+(C_i,X_i)dG_{X_i}(C_i)
 \\ &\quad\times \prod_{i:\Delta_i=1,M_{+,i}=0}dF_{X_i}(T_i)
       \int_{[T_i,\tau_{X_i}]}\{1-\eta_+(c,X_i)\}\,dG_{X_i}(c).
 \end{aligned}\label{b:partiallikelihood}\end{equation}
Every positive contributes its observed $T_i$. For a missing $C_i$, the integral starts at $T_i$ because an event requires $T_i\le C_i$.

Alternatively, let $V$ be auxiliary information observed for every positive. Suppose $C$ is missing at random among positives, with
\[
 M_+\perp C\mid(\Delta=1,T,X,V),\qquad
 \pi(T,X,V)=\Pr(M_+=1\mid\Delta=1,T,X,V)>0
\]
almost surely. For any integrable $h(T,C,X,V)$, weighting by the inverse recording probability gives
\[
 E\left\{\left.\frac{M_+h(T,C,X,V)}{\pi(T,X,V)}\,\right|\Delta=1\right\}
 =E\{h(T,C,X,V)\mid\Delta=1\}.
\]
Set the weighted term to zero when $M_+=0$. Because $(M_+,T,X,V)$ is observed for every positive, we can identify $\pi$ and recover the joint law of $(T,C,X,V)$ among positives. Together with the cohort status law, it identifies $F_x$ on $[0,\tau_x]$ and $G_x$ under the assumptions of Theorem~\ref{b:identification}. Recording may depend on $T$ among positives and is unrestricted among negatives.

When MAR holds among positives given $(T,X)$ alone, the recording factor depends only on the observed $(M_+,T,X)$. Provided the parameters of the recording factor are variation-independent of the parameters in the remaining likelihood factors, we may omit the factor when estimating $(F,G)$. In that case, the contribution of a positive with missing $C$ is $dF_x(T)\Pr(C\ge T\mid X=x)$. Recording all censoring times of negatives makes the ordinary right-censoring data $(\min(T,C),\Delta)$ available for everyone.

\section{Continuous-time experiments}\label{b:simulation}
\subsection{Comparison with weighting and imputation}\label{b:recording-experiment}
At each of $n=400,800,1600$, we apply both recording mechanisms to the same 1000 cohorts. \citet{Gu2024} used these sample sizes for interval-censored multistate data. We observe both times for every positive. A recorded assessment establishes $C\ge0.05$ for a negative. At $X=1$ without an assessment, the longest follow-up component has 12 or 24 times the recording odds of the shortest. Both mechanisms give the same missingness probability within each covariate and assessment stratum, averaging 57.5\% among negatives.

We estimate the log hazard ratio and risk at time 0.6 averaged equally over $X=0,1$. Complete case analysis uses event times and recorded censoring times of negatives, and the benchmark uses event pairs and cohort status. For negatives, inverse probability weighting and multiple imputation assume recording is independent of $C$ within covariate and assessment strata. We implement imputation by averaging the complete data score over the fitted missing-time distribution. The proposed likelihood estimates the event, censoring, assessment and recording parameters, including both recording slopes, under correct specification.

\begin{table}[tb]\centering\small\setlength{\tabcolsep}{3.25pt}
\caption{Mean squared error (MSE) by method, divided by the proposed MSE for the same target and setting. CC, IPW, MI and LQ denote complete case analysis, inverse probability weighting, multiple imputation and the Li--Qin-type benchmark, respectively.}\label{b:recording-comparison}
\begin{tabular}{@{}r l rrrrr rrrrr@{}}\toprule
 & & \multicolumn{5}{c}{Log hazard ratio} & \multicolumn{5}{c}{Standardized risk}\\
\cmidrule(lr){3-7}\cmidrule(lr){8-12}
$n$ & Recording odds ratio & Proposed & CC & IPW & MI & LQ & Proposed & CC & IPW & MI & LQ\\\midrule
400 & 12 & 1.00 & 1.62 & 1.87 & 1.87 & 3.56 & 1.00 & 5.86 & 1.21 & 1.21 & 1.95\\
400 & 24 & 1.00 & 1.82 & 2.18 & 2.18 & 3.51 & 1.00 & 5.44 & 1.43 & 1.43 & 1.96\\
800 & 12 & 1.00 & 2.67 & 2.94 & 2.94 & 3.26 & 1.00 & 10.16 & 1.96 & 1.96 & 1.76\\
800 & 24 & 1.00 & 3.13 & 3.60 & 3.60 & 3.26 & 1.00 & 9.61 & 2.47 & 2.48 & 1.82\\
1600 & 12 & 1.00 & 5.24 & 5.55 & 5.54 & 3.42 & 1.00 & 17.72 & 3.31 & 3.31 & 1.62\\
1600 & 24 & 1.00 & 6.22 & 6.99 & 6.99 & 3.42 & 1.00 & 17.72 & 4.48 & 4.49 & 1.77\\
\bottomrule\end{tabular}
\end{table}

All four comparators have larger mean squared error (MSE) for both targets at every sample size in Table~\ref{b:recording-comparison}. All 48 pointwise paired 95\% Monte Carlo intervals for the ratios lie above one. At $n=800$ and recording odds ratio 12, weighting and imputation each have 1.96 times the proposed risk MSE. At odds ratio 24 these ratios are 2.47 and 2.48. Both underestimate risk by 5.22 percentage points, and their nominal 95\% intervals cover in 44.1\% and 43.9\% of replications. The proposed estimator has bias $-0.86$ points and coverage 94.2\%. It reduces squared bias relative to weighting and imputation, and variance relative to the benchmark. The ratio of the risk variance bound for the benchmark to that for the proposed likelihood is 2.16, and the finite-sample MSE ratio is 1.82 (Supplementary Section~\ref{s:recording-comparison}).

\subsection{Recording among positives and application-scale calibration}\label{b:duke-calibration}
To evaluate \eqref{b:earlyIF}, we observe the event times of all positives and set $C\ge0.5$. Among positives, recording depends on $C$ and some complete pairs have $C=1$ (Supplementary Section~\ref{s:calibration-experiment}). The proportion of the cohort with an event by 0.5 estimates $F(0.5)$. Among recorded endpoint pairs the corresponding proportion estimates $F(0.5)/F(1)$. Their ratio estimates $F(1)=0.4$ without fitting the recording probability. Across 1000 replications per sample size, root mean squared error is 0.05895 at $n=500$ and 0.02939 at $n=2000$. The nominal 95\% intervals based on the joint influence functions cover in 96.7\% and 95.2\% of replications, respectively.

We resampled Duke covariates and generated 600 cohorts of 900 patients under the proposed fit in Section~\ref{b:application}. Using 597 valid benchmark fits and all 600 proposed fits, we found that the ratio of the benchmark MSE to the proposed MSE was 1.66 for five-year recurrence risk and 1.09 for the log hazard ratio comparing oestrogen receptor groups. Counting the three benchmark failures as noncoverage, we obtained 95\% interval coverage of 94.0\% (proposed) and 93.8\% (benchmark) for risk and 95.2\% and 94.3\% for the log hazard ratio. We also studied information across missingness rates, recording-model misspecification and dependent censoring (Supplementary Section~\ref{supp:missingness-sweep}).

\section{Breast cancer recurrence in the Duke cohort}\label{b:application}
We studied first local or distant recurrence in 890 initially nonmetastatic Duke breast cancer patients \citep{Saha2018,Duke2021}. We assumed ascertainment through the last electronic medical record contact or death, censored at death and capped follow-up five years after diagnosis. Dated local or distant recurrence-free assessments bounded follow-up from below, establishing the capped end for 42 patients assessed at or beyond five years. Exact end dates remained missing for 7 of 83 patients with recurrence and 191 of 807 patients without recorded recurrence within five years. Covariates were age at diagnosis, oestrogen receptor (ER) status, human epidermal growth factor receptor 2 (HER2) status and suspicious lymph nodes on magnetic resonance imaging (Supplementary Section~\ref{s:duke-details}).

All five methods assumed Weibull proportional hazards. The complete case analysis included all 83 patients with recurrence and the 616 patients without recurrence within five years whose censoring times were recorded. Inverse probability weighting \citep{SeamanWhite2013} and parametric multiple imputation assumed time-independent recording among negatives given covariates and the capped last assessment time. For imputation we integrated the complete data score over missing times. The Li--Qin-type benchmark used cohort status and recurrence records. We added recording indicators for negatives, retained times and assessment categories (cutpoints at three, four and five years), allowing category and recording probability to vary by censoring interval. Both likelihoods assumed independent censoring given covariates and, among recurrences, missingness at random of end dates given recurrence time and covariates. Supplementary Section~\ref{s:application-inference} gives the likelihood for the assessment categories and the joint influence functions for the five methods.

\begin{table}[tb]\centering\footnotesize
\setlength{\tabcolsep}{3pt}
\caption{Duke recurrence hazard ratios and five-year recurrence risk standardized to all 890 patients, with asymptotic 95\% confidence intervals. Reference groups are oestrogen receptor (ER) positive, human epidermal growth factor receptor 2 (HER2) negative and no suspicious nodes. IPW, inverse probability weighting.}\label{b:duke-results}
\begin{tabular}{@{}lccccc@{}}\toprule
Method & \shortstack{Age\\per decade} & \shortstack{ER\\negative} & \shortstack{HER2\\positive} & \shortstack{Suspicious\\nodes} & \shortstack{Five-year\\risk (\%)}\\\midrule
Complete case & 0.94 (0.75, 1.16) & 1.87 (1.16, 3.02) & 0.63 (0.34, 1.18) & 2.18 (1.37, 3.47) & 16.2 (13.2, 19.7)\\
IPW & 0.98 (0.80, 1.20) & 1.72 (1.04, 2.86) & 0.66 (0.35, 1.25) & 2.36 (1.46, 3.81) & 12.5 (10.1, 15.3)\\
Multiple imputation & 0.94 (0.75, 1.17) & 1.96 (1.23, 3.14) & 0.65 (0.35, 1.22) & 2.31 (1.47, 3.64) & 12.8 (10.4, 15.7)\\
Li--Qin-type & 0.96 (0.73, 1.26) & 2.46 (1.40, 4.33) & 0.58 (0.27, 1.26) & 2.75 (1.59, 4.73) & 34.7 (26.0, 44.4)\\
Proposed & 0.94 (0.75, 1.17) & 1.97 (1.23, 3.15) & 0.66 (0.35, 1.23) & 2.32 (1.47, 3.65) & 12.9 (10.4, 15.8)\\
\bottomrule
\end{tabular}
\end{table}

\begin{figure}[tb]
  \centering
  \includegraphics[width=.79\linewidth]{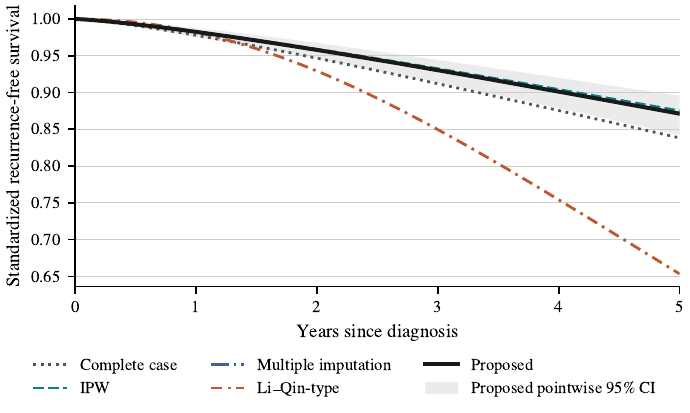}
  \caption{Duke recurrence-free survival standardized to all 890 patients. Shading gives the proposed likelihood's pointwise 95\% confidence intervals (CI). IPW, inverse probability weighting.}
  \label{b:duke-curves}
  \par\smallskip\noindent\textit{Alt text:} After year two the Li--Qin-type curve falls most steeply. Five-year survival is 0.65 for the benchmark, 0.84 for complete case analysis and about 0.87 for the proposed, weighted and imputed analyses.
\end{figure}

Standardized five-year recurrence risks for all 890 patients were 12.9\% (proposed), 12.8\% (imputation), 12.5\% (weighting) and 34.7\% (benchmark) (Table~\ref{b:duke-results}). The curves separated chiefly after year two (Figure~\ref{b:duke-curves}). The proposed minus benchmark difference was $-21.8$ percentage points (paired 95\% confidence interval $-29.6$, $-14.0$). In 597 paired simulated fits (Section~\ref{b:duke-calibration}), the central 95\% range of risk differences was $-2.53$ to 1.50 points (minimum $-4.14$). Under the common distribution fitted by the proposed likelihood, with the recording and assessment coefficients estimated, the ratio of the variance bound for the proposed likelihood to that for the benchmark was 0.62 for five-year risk and 0.90 for the log hazard ratio comparing ER groups (Supplementary Section~\ref{s:duke-common-information}). At the respective fits, the sandwich variance ratio for the log hazard ratio was 0.70.

\begin{table}[tb]\centering\small
\caption{Duke follow-up $C$ in years since diagnosis, capped at five. Among all 890 patients, exact times give a minimum count for each pattern. Differences are expected counts minus these minima, with pointwise 95\% patient-level confidence intervals (CI).}\label{b:duke-record-checks}
\setlength{\tabcolsep}{4pt}\begin{tabular}{llrrr}\toprule
Pattern & Fit & Minimum & Expected & Difference (95\% CI)\\\midrule
Negative, $C=5$ & Li--Qin-type & 248 & 55.9 & $-192.1$ ($-237.4$, $-146.7$)\\
 & Proposed &  & 260.1 & $12.1$ ($-2.3$, $26.4$)\\
Recurrence, $C<3$ & Li--Qin-type & 35 & 37.6 & $2.6$ ($-0.6$, $5.7$)\\
 & Proposed &  & 7.3 & $-27.7$ ($-37.3$, $-18.2$)\\
\bottomrule\end{tabular}
\end{table}

Exact dates confirmed five-year follow-up for at least 248 negatives, against benchmark and proposed expectations of 55.9 and 260.1 (Table~\ref{b:duke-record-checks}). Beyond four years, 340 exact dates and 104 additional assessments established a minimum of 444 negatives (Corollary~\ref{b:lower-bound-compatibility}). The corresponding expectations were 78 and 430. Among 890 patients the proposed fit predicted 7.3 recurrences with follow-up ending before year three. We counted exactly 35. All seven recurrence patients with missing end dates had assessments beyond year three. The shortfall persisted after conditioning on recurrence time and when allowing the baseline recurrence hazard to change at year three (Supplementary Section~\ref{s:duke-pattern-checks}).

\section{Discussion}\label{b:discussion}
Under the conditions of \S\ref{b:model}, event pairs and cohort status identify survival through the analysis endpoint. A candidate matching those records is compatible under unrestricted recording exactly when, at almost every covariate value, its probability of negatives on each measurable time set equals or exceeds the probability of negatives with recorded $C$ there. Assessments beyond a threshold add patients with missing exact times to the minimum count followed past it.

At distributions where unrestricted recording can offset local changes in the censoring-time distribution among negatives (\S\ref{b:variance-bounds}), the variance bounds agree. In a regular, correctly specified structured recording model, a smooth scalar target gains precision exactly when the additional score along its least favourable direction in the reduced experiment lies outside the span of the recording scores (Proposition~\ref{new:profile-information}). With a common unknown recording probability in the two-time example, retaining times lowers the later-risk bound and preserves the early-risk bound. In both main simulations favouring long follow-up, the proposed estimator had the lowest mean squared errors among five methods for standardized risk and the log hazard ratio at all three sample sizes.

In Duke, the benchmark underpredicted five-year follow-up among patients without recorded recurrence, and the proposed fit underpredicted follow-up ending before year three among those with recurrence. Independent recurrence and follow-up records would help assess both risk estimates. In a separate simulation with fixed conditional margins, we generated event and censoring times from a bivariate normal pair with correlation $0.35$. Fitting the proposed model under conditional independence, we underestimated standardized risk at $0.6$ by $8.88$ percentage points on average ($n=8000$, Supplementary Section~\ref{s:stress}).

\section*{Supplementary material}
The Supplementary Material contains proofs, computational details and sensitivity analyses. Supplementary Sections~\ref{s:missing-c-examples} and \ref{sec:additional-applications} give further examples of missing follow-up and analyses of ICU admission in Tocantins and survival in the Pediatric Brain Cancer project PBCA-US, respectively.

\section*{Data availability}
The Duke analysis uses the \emph{Clinical and Other Features} workbook from version~3 of the Duke Breast Cancer MRI collection at The Cancer Imaging Archive \citep{Duke2021}. Supplementary Section~\ref{sec:additional-applications} identifies the releases used for Brazil's severe acute respiratory infection surveillance system (SIVEP-Gripe) and the International Cancer Genome Consortium.
\section*{Declaration of the use of generative AI and AI-assisted technologies}
During the preparation of this work the authors used ChatGPT (OpenAI) and Claude (Anthropic) in order to draft and translate text, derive mathematical results, develop code and check consistency. After using these services the authors reviewed and edited the content as necessary and take full responsibility for the content of the publication.
\section*{Acknowledgement}
Takahiro Hoshino is also affiliated with the RIKEN Center for Advanced Intelligence Project and is a visiting professor at the London School of Economics and Political Science. This work was supported by the Japan Society for the Promotion of Science (JSPS) Grants-in-Aid for Scientific Research (KAKENHI), Grant Number JP25K21651, and by the Japan Science and Technology Agency (JST) Core Research for Evolutional Science and Technology (CREST), Grant Number JPMJCR2665.

\clearpage
\pdfbookmark[0]{Supplementary material}{supplementary}
\begin{center}{\LARGE\bfseries Supplementary material}\end{center}
\newcommand{\supplementcounter}[1]{\setcounter{#1}{0}%
  \expandafter\def\csname the#1\endcsname{S\arabic{#1}}%
  \expandafter\def\csname theH#1\endcsname{supp.\arabic{#1}}}
\supplementcounter{section}
\supplementcounter{equation}
\supplementcounter{figure}
\supplementcounter{table}
\supplementcounter{theorem}
\supplementcounter{proposition}
\supplementcounter{corollary}
\supplementcounter{lemma}
\section{Examples of missing censoring times among negatives}\label{s:missing-c-examples}
Table~\ref{s:missing-c-examples-table} gives one row per cohort, with Article linking to the publication that identifies the study project or registry use and File linking to the main data source. For the denominator, we count the patients (notifications in Tocantins) classified as negative for the stated endpoint, using the analysis cohort where this supplement defines one, with its analysis window where applicable. The numerator counts those negatives whose exact censoring time $C$, on the same time scale as the event in that row, remained undetermined after we checked the other released fields applicable to the cohort for timing information.

\begin{table}[!htbp]\centering\small
\setlength{\tabcolsep}{4pt}
\caption{Examples of unavailable exact censoring times among negatives.}\label{s:missing-c-examples-table}
\begin{tabular}{@{}>{\raggedright\arraybackslash}p{.255\textwidth}>{\raggedright\arraybackslash}p{.275\textwidth}rl@{}}\toprule
Cohort & Endpoint & Missing $C$ / negatives & Sources\\\midrule
Duke breast cancer & First local or distant recurrence & 191/807 (23.67\%) & \href{https://doi.org/10.1038/s41416-018-0185-8}{Article}, \href{https://www.cancerimagingarchive.net/wp-content/uploads/Clinical_and_Other_Features.xlsx}{File}\\
SIVEP-Gripe, Tocantins & First intensive care unit admission & 475/2,141 (22.19\%) & \href{https://doi.org/10.1016/S2213-2600(20)30560-9}{Article}, \href{https://s3.sa-east-1.amazonaws.com/ckan.saude.gov.br/SRAG/2020/INFLUD20-23-03-2026.parquet}{File}\\
ICGC PBCA-US & All-cause death from diagnosis & 95/135 (70.37\%) & \href{https://doi.org/10.1002/ajmg.a.64076}{Article}, \href{https://icgc.xenahubs.net/download/donor/donor.all_projects.phenotype.gz}{File}\\
Chinese Liver Cancer Atlas & Recurrence after resection & 217/217 (100.00\%) & \href{https://doi.org/10.1038/s41586-024-07054-3}{Article}, \href{https://static-content.springer.com/esm/art\%3A10.1038\%2Fs41586-024-07054-3/MediaObjects/41586_2024_7054_MOESM3_ESM.xlsx}{File}\\
ICGC ESAD-UK & All-cause death from diagnosis & 40/198 (20.20\%) & \href{https://doi.org/10.1038/s41588-018-0331-5}{Article}, \href{https://icgc.xenahubs.net/download/donor/donor.all_projects.phenotype.gz}{File}\\
PCAWG, selected projects & All-cause death from diagnosis & 194/832 (23.32\%) & \href{https://doi.org/10.1038/s41586-020-1969-6}{Article}, \href{https://object.genomeinformatics.org/icgc25k-open/PCAWG/clinical_and_histology/pcawg_donor_clinical_August2016_v9.xlsx}{File}\\
MSK-IMPACT & All-cause death from sample collection & 2,071/7,420 (27.91\%) & \href{https://doi.org/10.1038/nm.4333}{Article}, \href{https://media.githubusercontent.com/media/cBioPortal/datahub/master/public/msk_impact_2017/data_clinical_patient.txt}{File}\\
ICGC medulloblastoma & All-cause death from diagnosis & 16/94 (17.02\%) & \href{https://doi.org/10.1038/nature11284}{Article}, \href{https://static-content.springer.com/esm/art%3A10.1038%2Fnature11284/MediaObjects/41586_2012_BFnature11284_MOESM266_ESM.zip}{File}\\
QCMG/UQ pancreatic cancer & All-cause death from diagnosis & 91/140 (65.00\%) & \href{https://doi.org/10.1038/nature16965}{Article}, \href{https://media.githubusercontent.com/media/cBioPortal/datahub/master/public/paad_qcmg_uq_2016/data_clinical_patient.txt}{File}\\
\bottomrule
\end{tabular}
\end{table}

The reconciled analysis cohort in Section~\ref{s:duke-details} is the basis for the Duke counts. We applied the analysis window and eligibility rules in Section~\ref{sec:app-sivep} to obtain the Tocantins counts. The 135 patients recorded alive in the PBCA-US analysis cohort (Section~\ref{sec:app-pbca}) are the negatives. Among negatives, a positive follow-up interval or survival time in days gives an exact censoring time. The donor release retains a whole-year age at last follow-up but no exact time for 95 negatives.

For the PCAWG row, we used the original donor workbook, the patient file, the sample file and the linked \href{https://media.githubusercontent.com/media/cBioPortal/datahub/master/public/pancan_pcawg_2020/data_timeline_status.txt}{status timeline}. We included only non-US projects and omitted PACA-AU, PBCA-DE, ESAD-UK, PACA-CA and LAML-KR. The patient file has the value 0 in the \texttt{OS\_MONTHS} field (overall survival in months) for seven PCAWG negatives. We counted their exact censoring times as missing because neither the donor workbook nor the status timeline gave a follow-up time for them. The ESAD-UK row refers to that project in ICGC release~28, and the PCAWG row to the projects selected above. Of the patients in the Chinese Liver Cancer Atlas source table, 217 are explicitly coded as having no recurrence, and the table gives no exact censoring time for any of them. The published patient file for QCMG/UQ pancreatic cancer has separate fields for vital status and last-follow-up duration, and the MSK-IMPACT patient file has separate fields for living status and survival duration. The MSK-IMPACT \href{https://media.githubusercontent.com/media/cBioPortal/datahub/master/public/msk_impact_2017/data_clinical_sample.txt}{sample file} supplies no further survival duration. Both the overall survival time and the progression-free survival time are absent for 16 negatives in the original supplementary table for medulloblastoma.

Published reports also describe instances in which negative status is known and exact censoring time is missing. In a cohort of 159 patients with advanced cervical cancer, \citet{supp-Tadevosyan2026} reported 62 patients alive at last follow-up, including one whose survival time was missing. The authors omitted that patient and two patients of unknown vital status before Kaplan--Meier estimation. In an international study of diffuse-type tenosynovial giant-cell tumours, \citet{supp-Mastboom2019} reported that some centres did not record follow-up time for nonrecurrent patients, and the authors retained those patients by multiple imputation.

\section{Observation schemes and identification}\label{s:identification-proof}

\subsection{Observation schemes and retained information}\label{s:observation-schemes}\label{v8:assumption-examples}
Table~\ref{s:scheme-table} locates the available records in the observation model. Throughout, P and N are event-observation states, and $C$ is defined on the same clock for both states. The censoring time $C$ of a positive is an additional follow-up record, beyond the event time supplied by ordinary right censoring.
\begin{table}[tbp]
\centering\small\setlength{\tabcolsep}{3pt}
\caption{Observation schemes within a fixed analysis window. The reconstruction statements use the independence and support conditions in the main text.}\label{s:scheme-table}
\begin{tabular}{p{.22\textwidth}p{.43\textwidth}p{.25\textwidth}}\toprule
Scheme&Retained information&Role\\\midrule
Ordinary right censoring&All $(X,\Delta)$; $T$ of positives and $C$ of negatives&Usual survival likelihood\\
Truncated pairs&$(T,C)$ for selected events; no cohort status proportion&Relative distribution in the stated window\\
Known-total-size pairs&Event pairs and cohort status; censoring times of negatives discarded&Benchmark likelihood \eqref{b:LQ}\\
Selective time recording&Event pairs and cohort status; recording indicators of negatives and retained $C$&Proposed likelihood \eqref{b:likelihood}\\
Current status&$X,C,\Delta$; no exact event times&A different observation likelihood\\\bottomrule
\end{tabular}
\end{table}
Section~\ref{b:positive} gives the recording conditions when censoring times are also missing for some positives and every event time remains available.

\subsection{Notation and reconstruction when all censoring times of positives are recorded}\label{s:reconstruction-proof}
For positive--negative (PN) data, write $\Delta=\mathbf1(T\le C)$, $F_x(t)=\Pr(T\le t\mid X=x)$, $G_x(c)=\Pr(C\le c\mid X=x)$ and $S_x=1-F_x$. A positive individual has $\Delta=1$ and an observed event time $T$; a negative individual has $\Delta=0$. In this subsection all censoring times of positives are observed. The recording indicator $M$ is observed for every negative individual. All calculations involving $\Delta h(T,C)$ evaluate $h$ only for positives and assign zero otherwise. We work conditionally on a fixed covariate value $x$ and suppress $x$ where this causes no ambiguity.

Assume $T\perp C\mid X=x$, $0<C\le\tau_x$, $F_x$ is continuous with $F_x(0)=0$, $F_x(C)>0$ almost surely, and the upper endpoint of the censoring-time support of positives is $\tau_x$. Put $a_x=F_x(\tau_x)>0$, $p_x=\Pr(\Delta=1\mid X=x)\in(0,1]$, $R_x(t)=F_x(t)/a_x$ and $H_{+,x}(dc)=\Pr(C\in dc\mid\Delta=1,X=x)$. Conditional independence gives
\[
 \Pr(T\in dt,C\in dc,\Delta=1\mid x)=\mathbf1(t\le c)dF_x(t)dG_x(c),\qquad
 p_x=\int F_x(c)dG_x(c).
\]
Consequently the conditional distribution function of $T$ given $C=c$ among positives is $Q_x(t\mid c)=F_x(t\wedge c)/F_x(c)$. Choose a full-measure set on which this identity holds for every rational $t$. Its censoring times have upper endpoint $\tau_x$, so there is a sequence $c_m\to\tau_x$ in this set; if there is an atom at $\tau_x$, take $c_m=\tau_x$. For rational $t<\tau_x$,
\[
 Q_x(t\mid c_m)\longrightarrow F_x(t)/F_x(\tau_x)=R_x(t).
\]
Continuity identifies $R_x$ throughout the analysis window. Integrating the joint law of $(T,C)$ among positives over event times yields
\[
 dH_{+,x}(c)=\frac{a_xR_x(c)}{p_x}dG_x(c),\qquad
 A_x=\int\frac{dH_{+,x}(c)}{R_x(c)}=\frac{a_x}{p_x}.
\]
Thus
\begin{equation}\label{s:reconstruction}
 a_x=p_xA_x,\qquad F_x(t)=p_xA_xR_x(t),\qquad
 dG_x(c)=\{A_xR_x(c)\}^{-1}dH_{+,x}(c).
\end{equation}
All terms on the right are identified from the cohort status and the $(T,C)$ pairs of positives. The recording mechanism of negative individuals is absent from this derivation, including when the original recording probability depends on their unobserved future event time.

Conversely, given a continuous distribution function $R_x$ on $[0,\tau_x]$ with $R_x(0)=0$ and $R_x(\tau_x)=1$, a censoring-time law $H_{+,x}$ for positives on $(0,\tau_x]$ with upper support endpoint $\tau_x$ and $R_x(C)>0$ almost surely under $H_{+,x}$, and $p_x\in(0,1]$ satisfying $A_x<\infty$ and $0<p_xA_x\le1$, the expressions in \eqref{s:reconstruction} define the distributions within the analysis window. Attach any continuous tail of mass $1-p_xA_x$ beyond $\tau_x$ to $F_x$. Then $G_x$ has mass one and $\int F_xdG_x=p_x$. Moreover, $\Pr(T\in dt,C\in dc,\Delta=1\mid X=x)$ becomes $p_xdR_x(t)dH_{+,x}(c)/R_x(c)$ on $t\le c$. This proves the reconstruction and the corresponding likelihood factorization.

\noindent\textbf{Roles of the cohort proportion and censoring support.}\phantomsection\label{v8:roster-support-examples}
The cohort proportion calibrates the event distribution even when all censoring times of negatives are absent. To see its role, fix a continuous normalized distribution function $R$ on $[0,1]$ and a censoring law $G$ on $(0,1]$. For each admissible $a\in(0,1)$, set $F_a(t)=aR(t)$ on this window and attach a continuous tail of mass $1-a$ beyond one. The conditional joint law of positives is
\[
 \Pr_a(T\in dt,C\in dc\mid\Delta=1)
 =\frac{1(t\le c)\,dR(t)dG(c)}{\int R\,dG},
\]
which does not depend on $a$, whereas $p_a=a\int R\,dG$. Thus the known cohort proportion distinguishes distributions having the same truncated-pair law. An observed proportion of positives from a sample with unknown status-specific selection probabilities cannot supply this calibration.

The condition $F(C)>0$ also has a distinct role. Put $R(t)=0$ for $t\le1/2$ and $R(t)=2t-1$ for $1/2<t\le1$. Let $C$ equal one with probability $g$ and $1/4$ otherwise, independently of $T$. Take $(a,g)=(0.4,0.5)$ or $(0.5,0.4)$ and use $F_a=aR$ within the window. If all censoring times of negatives are absent, both models give $p_a=ag=0.2$, censoring time one for positives, and event-time law $R$ for positives. Their observed laws coincide, although their $F_a(1)$ differ. The censoring mass at $1/4$, where $F_a(1/4)=0$, produces no positive record. The support assumption excludes this unobserved mass. This example uses a continuous event-time distribution and censoring atoms permitted by the observation model.

\subsection{Plug-in consistency and normalized-distribution estimation}\label{s:plugin-consistency}
Let $\widehat R_x$, $\widehat p_x$ and $\widehat H_{+,x}$ estimate $R_x$, $p_x$ and the distribution of $C$ among positives with $X=x$, and set $\widehat A_x=\int\widehat R_x(c)^{-1}\,d\widehat H_{+,x}(c)$. If $R_x(c)\ge r_0>0$ almost surely under both $H_{+,x}$ and $\widehat H_{+,x}$, $\sup_t|\widehat R_x(t)-R_x(t)|=o_p(1)$, $\widehat p_x\to_p p_x$ and $\int R_x^{-1}d(\widehat H_{+,x}-H_{+,x})=o_p(1)$, then, with probability tending to one,
\[
 |\widehat A_x-A_x|\le\frac{2}{r_0^2}\sup_c|\widehat R_x(c)-R_x(c)|+
 \left|\int\frac{d(\widehat H_{+,x}-H_{+,x})(c)}{R_x(c)}\right|=o_p(1).
\]
The product representation gives uniform consistency of $\widehat F_x=\widehat p_x\widehat A_x\widehat R_x$. The same inequality proves uniformity over covariates when its assumptions hold uniformly. Averaging $\widehat F(t\mid X_i)$ over the full cohort is consistent by the uniform bound and the law of large numbers.

For a single stratum define $B(t)=E\{\Delta\mathbf1(T\le t)\}$, $D(u)=E\{\Delta\mathbf1(T\le u\le C)\}$ and $Q(u)=\Pr(C\ge u)$. Independence gives $dB(u)=Q(u)dF(u)$ and $D(u)=F(u)Q(u)$. Therefore, wherever the denominator is positive,
\[
 R(t)=\exp\left\{-\int_{(t,\tau]}\frac{dB(u)}{D(u)}\right\}.
\]
The empirical product-integral version is the reverse product-limit estimator. With distinct event times $u_j$ of positives, counts $d_j$ and reverse risk-set sizes $Y_j=\sum_i\Delta_i\mathbf1(T_i\le u_j\le C_i)$, it is $\widehat R(t)=\prod_{u_j>t}(1-d_j/Y_j)$. Normal approximation at a vanishing reverse-risk denominator requires the corresponding endpoint integrability; the terminal-atom construction below supplies an explicit regular case.

\subsection{Influence functions for probability-scale reconstruction}\label{s:scale-influence}
Work first in a single covariate stratum. Let $O$ be the observation of one cohort member, $P$ its conditional law in that stratum, and $P_n$ the empirical measure of its $n$ members. Suppose $R(C)\ge r_0>0$ and the distribution-function estimator $\widehat R$ has an asymptotically linear expansion uniformly on the target and censoring-time ranges. Assume its mean-zero influence functions $\{\phi_R(t;\cdot)\}_t$ form a $P$-Donsker class with a square-integrable envelope. Let $s_P(dc)=\Pr(\Delta=1,C\in dc)$. The estimator $\widehat a=P_n\{\Delta/\widehat R(C)\}$ satisfies
\begin{align*}
 \widehat a-a={}&(P_n-P)\{\Delta/R(C)\}
 -\int\frac{\widehat R(c)-R(c)}{R(c)^2}s_P(dc)+o_p(n^{-1/2}),\\
 \phi_a(O)={}&\Delta/R(C)-a-\int\frac{\phi_R(c;O)}{R(c)^2}s_P(dc),\\
 \phi_F(t;O)={}&R(t)\phi_a(O)+a\phi_R(t;O).
\end{align*}
The reciprocal expansion has a quadratic remainder of order $O_p(n^{-1})$; stochastic equicontinuity controls its empirical-process remainder. Monotone reciprocal distribution functions bounded by $2/r_0$ form a Donsker class. The product expansion of $\widehat a\widehat R(t)$ then gives the last expression. A finite-dimensional central limit theorem and consistent empirical covariance estimation yield pointwise intervals and joint inference at any fixed finite set of interior times.

An explicit construction is available when $\Pr(C=\tau)>0$. Put $p_\tau=\Pr(\Delta=1,C=\tau)>0$. Conditional independence gives $\Pr(T\le t\mid\Delta=1,C=\tau)=R(t)$, so
\[
 \widehat R_\tau(t)=\frac{\sum_i\Delta_i\mathbf1(C_i=\tau)\mathbf1(T_i\le t)}{\sum_i\Delta_i\mathbf1(C_i=\tau)},\qquad
 \phi_R(t;O)=\frac{\Delta\mathbf1(C=\tau)}{p_\tau}\{\mathbf1(T\le t)-R(t)\}.
\]
The empirical process of the bounded indicator class is Donsker. The probability that the denominator is zero is $(1-p_\tau)^n\to0$. Plugging this $\phi_R$ into the preceding formula gives an explicit influence-function estimator. The variance estimate uses the sample covariance of all reconstructed influence functions, including their covariance through the same cohort. A bootstrap that resamples individuals from the full cohort is valid by the functional delta method for empirical integrals, ratios with positive denominator, and bounded reciprocal maps. Resampling positives alone would omit the variability of the cohort proportion.

With finitely many strata, let $n$ now denote the full cohort size, $\pi_k=\Pr(X=k)>0$, and $\widehat\pi_k=n_k/n$, where $n_k$ is the stratum size. Write $\phi_{F,k}^{\rm cond}(t;O)$ for the influence function just derived under $X=k$. Its full-cohort counterpart is $\phi_{F,k}^{\rm coh}(t;O)=\mathbf1(X=k)\phi_{F,k}^{\rm cond}(t;O)/\pi_k$, defined as zero outside stratum $k$. For $\Psi_t=\sum_k\pi_kF_k(t)$, standardization using the empirical stratum proportions gives
\[
 \phi_{\Psi_t}(O)=F_X(t)-\Psi_t+\sum_k\pi_k\phi_{F,k}^{\rm coh}(t;O).
\]
The term $F_X(t)-\Psi_t$ accounts for estimating the stratum proportions. In a fixed-dimensional regression model with full parameter $\vartheta$, score $s_\vartheta$, and influence function $\phi_\vartheta$, the same expansion gives $F(t\mid X;\vartheta_0)-\Psi_t+\dot\Psi_t^{\mathsf T}\phi_\vartheta(O)$, where $\dot\Psi_t=E\{\partial_\vartheta F(t\mid X;\vartheta_0)\}$.

\section{Observed data likelihood and profiling the recording mechanism}\label{s:likelihood-proof}

\subsection{Likelihood contributions and endpoint cases}\label{s:likelihood-patterns}
Conditionally on $X=x$, a recorded positive contributes $dF_x(t)dG_x(c)$ on $t\le c$. Let $\rho(c,x)=\Pr(M=1\mid\Delta=0,C=c,X=x)$. If the original recording probability depends on the unobserved $T$, $\rho$ denotes its conditional average over $T>c$. The three observation categories have contributions
\[
 dF_x(t)dG_x(c),\qquad S_x(c)\rho(c,x)dG_x(c),\qquad
 \int S_x(c)\{1-\rho(c,x)\}dG_x(c).
\]
Multiplying them over the full cohort yields the observed data likelihood. With $\rho\equiv0$, all negatives contribute $\int S_xdG_x$, giving the benchmark likelihood $L_{\rm LQ}$ in~\eqref{b:LQ}. Without covariates, reversing the time order gives the truncation likelihood with known cohort size. With a known design $\rho\equiv1$, factorizing $\prod_i dG_{X_i}(C_i)$ leaves the usual right-censoring likelihood in $F$, provided the parameters of $F$ and $G$ are variation independent. If no negative with recorded $C$ occurs in a finite sample and $\rho$ is unrestricted, the supremum is attained at $\rho\equiv0$, because each unrecorded-negative factor is bounded above by $\int S_xdG_x$.

\subsection{Compatibility of recorded censoring times of negatives}\label{s:compatibility-proof}
For a measurable set $B$, define $\nu_x(B)=\Pr(\Delta=0,M=1,C\in B\mid X=x)$ and $\mu_{F,G,x}(B)=\int_BS_x(c)dG_x(c)$. Any compatible model satisfies $\nu_x(dc)=\rho(c,x)\mu_{F,G,x}(dc)$ and hence $\nu_x\le\mu_{F,G,x}$. Conversely, suppose a candidate $(F,G)$ is compatible with the reduced observation, which consists of $X$, the cohort status and $(T,C)$ pairs of positives, and $\nu_x\le\mu_{F,G,x}$ for every measurable set. By the Radon--Nikodym theorem, there is a derivative
\[
 \rho(c,x)=\frac{d\nu_x}{d\mu_{F,G,x}}(c)\in[0,1]\quad\mu_{F,G,x}\hbox{-almost everywhere}.
\]
Standard Borel value spaces admit a jointly measurable version. Set $\rho=0$ on null sets and, after generating $(T,C,X)$, record the censoring time of a negative with Bernoulli probability $\rho(C,X)$. This construction reproduces the recorded-negative law; the unrecorded probability is $\mu_{F,G,x}((0,\tau_x])-\nu_x((0,\tau_x])$. It also preserves the reduced law. This proves necessity and sufficiency. Once $F$ and $G$ are identified, the effective $\rho$ is identified $\mu_{F,G,x}$-almost everywhere, although a recording mechanism depending on future $T$ need not be separately identified.

\noindent\textit{Proof of Corollary~\ref{b:lower-bound-compatibility}.}
Fix $x$. After subtracting the observed joint measure of $(L,C)$ for exact records through its $C$ marginal $\nu_x$, the remaining $C$ marginal must be $\kappa_x$. Its total mass is $\Pr(\Delta=0,M=0\mid X=x)$, which is also the mass of $\lambda_x$. The order $L\le C$ requires the stated tail inequalities. Conversely, let $q$ be this common mass. If $q>0$, let $Q_L$ and $Q_C$ be the generalized inverse distribution functions of $\lambda_x/q$ and $\kappa_x/q$. The tail inequalities give $Q_L(u)\le Q_C(u)$ for $0<u<1$, including when either distribution has atoms. For $U$ uniform on $(0,1)$, multiply the distribution of $(Q_L(U),Q_C(U))$ by $q$ and assign this measure to $M=0$. Assign the observed joint measure of $(L,C)$ to $M=1$. For $q=0$ only the latter is needed. The resulting measure has $C$ marginal $\mu_{F,G,x}$. Disintegrating with respect to $C$ supplies a conditional distribution of $(M,L)$ that can be applied to negatives generated from the candidate $(F,G)$. On standard Borel spaces these kernels can be chosen measurably in $x$ because conditional distribution functions and their generalized inverses admit jointly measurable versions. This construction preserves the event records and the conditional independence of $T$ and $C$.

One can also check the candidate event distribution without estimating the censoring distribution for this check. For a fixed $h>0$, let $A_h$ indicate an observed event with exact $C<h$. Let $D_h$ indicate that an exact $C\ge h$, an event time $T\ge h$ or a lower bound $L\ge h$ for a negative was observed. Since $A_h=1$ requires $T\le C<h$ and $D_h=1$ requires $C\ge h$, conditional independence gives
\[
 E(A_h)\le E\{F_X(h)\Pr(C<h\mid X)\}\le E\{F_X(h)(1-D_h)\}.
\]
Both outer expectations can be evaluated using the candidate $F$ and the observed records.

\subsection{Profile likelihood}\label{s:profile-likelihood}
\noindent\textbf{Finite-support profile likelihood.}\phantomsection\label{s:finite-profile-proof}
In one stratum, let the censoring-time support be $c_1,\ldots,c_J$, set $w_j=S(c_j)\Pr(C=c_j)$ and $q=\sum_jw_j$, and let $z_j$ be the recorded-negative count at $c_j$. Let $n_0$ be the unrecorded-negative count and $n_N=n_0+\sum_jz_j$. For fixed $(F,G)$ write $a_j=w_j\rho(c_j)$. The contribution of negatives to the log likelihood is
\[
 b(a)=\sum_jz_j\log a_j+n_0\log\left(q-\sum_ja_j\right),
 \quad 0\le a_j\le w_j.
\]
Assume $q,n_N,n_0>0$ and a positive likelihood. The objective is concave and its optimum has positive residual $r=q-\sum_ja_j$. If $z_j=0$, taking $a_j=0$ does not decrease the objective. For $z_j>0$ and an inactive upper bound, differentiation gives $z_j/a_j=n_0/r=\lambda$. The Karush--Kuhn--Tucker conditions are therefore equivalent to
\[
 \widehat a_j=\min(w_j,z_j/\lambda),\qquad
 \frac{n_0}{\lambda}+\sum_j\min(w_j,z_j/\lambda)=q.
\]
The left side is continuous and strictly decreasing from infinity to zero, so the positive solution is unique. If every upper bound is inactive, $\lambda=n_N/q$, $\widehat a_j=qz_j/n_N$ and $r=qn_0/n_N$. Thus
\[
 \log\sup_\rho L(F,G,\rho)=\log L_{\rm LQ}+
 \sum_jz_j\log(z_j/n_N)+n_0\log(n_0/n_N),
\]
with $0\log0=0$. The added terms do not depend on $(F,G)$. The unrestricted multinomial maximum is an upper bound for every candidate; if a global benchmark-likelihood maximizer lies in this inactive region, it also attains the global profiled maximum. The event time remains continuous in this calculation; only the censoring-time support is finite.

\noindent\textbf{Resamples with no unrecorded censoring time among negatives.}\phantomsection\label{s:zero-unrecorded-profile}
Suppose all censoring times of positives are observed and a particular resample contains no unrecorded censoring time among negatives. The likelihood then factors as
\[
 L(\theta,\gamma,\alpha)
 =\left\{\prod_{i:\Delta_i=1}dF_\theta(T_i\mid X_i)
           \prod_{i:\Delta_i=0}S_\theta(C_i\mid X_i)\right\}
   \prod_{i=1}^n dG_\gamma(C_i\mid X_i)
   \prod_{i:\Delta_i=0}\rho_\alpha(C_i,X_i).
\]
Here $F_\theta$ and $G_\gamma$ are the conditional distribution functions of $T$ and $C$ given $X$ with $S_\theta=1-F_\theta$, and the event, censoring and recording parameters $\theta$, $\gamma$ and $\alpha$ are variation-independent. If the recording logit has an unrestricted intercept, sending that intercept to positive infinity while holding the remaining coefficients fixed gives $\rho_\alpha(C_i,X_i)\to1$ for every observed record. Since each recording probability is at most one,
\[
 \sup_\alpha L(\theta,\gamma,\alpha)
 =\left\{\prod_{i:\Delta_i=1}dF_\theta(T_i\mid X_i)\prod_{i:\Delta_i=0}S_\theta(C_i\mid X_i)\right\}\prod_i dG_\gamma(C_i\mid X_i).
\]
Thus, for fixed $\gamma$ with positive finite censoring likelihood, maximizing this expression over $\theta$ is equivalent to maximizing the usual right-censoring likelihood. This is a finite-sample profile identity under an unknown recording mechanism: it does not require the analyst to know that recording is complete in the population. A finite recording-parameter maximizer need not exist. The bootstrap implementation uses the exact event-parameter identity in these resamples and makes no confidence-interval claim for the boundary recording coefficients. Separate nuisance-only penalties on $\gamma$ and $\alpha$ preserve the event-parameter identity because the factorization remains additive in the log likelihood.

\section{Verified estimation in the continuous-time model}\label{new:supp-verified}
To prove Theorem~\ref{new:verified-inference}, we establish identification in Section~\ref{s:verified-identification}, positive definiteness in Section~\ref{s:verified-information}, and the local expansion and inference in Section~\ref{s:verified-inference-details}. Every interval in the partition of $[c_L,\tau]$ has positive length. There are at least two components when multinomial-logit coefficients are present; with one component those coefficients are omitted. A point component, if used, is placed at the known endpoint $\tau$. All component locations and interval endpoints are fixed rather than estimated. We use on each observation pattern the product of Lebesgue measure for each recorded time as a dominating measure, conditional on $X$. For $C$ we add the unit point mass at $\tau$ when a point component is used.

\subsection{Observed density and global identification}\label{s:verified-identification}
Write $f_x(t)$ for the Weibull density of $T$, $g_x(c)$ for the density of $C$ with its possible endpoint atom, and $e(t,c,x)$ for positive recording. The four conditional density contributions, with the state and recording pattern included, are
\begin{align}\label{new:four-density}
 p_{11}(t,c\mid x)&=f_x(t)g_x(c)e(t,c,x)1(t\le c),\\
 p_{10}(t\mid x)&=f_x(t)\int_{[t,\tau]}\{1-e(t,c,x)\}\,dG_x(c),\nonumber\\
 p_{01}(c\mid x)&=\{1-F_x(c)\}g_x(c)\rho(c,x),\nonumber\\
 p_{00}(x)&=\int\{1-F_x(c)\}\{1-\rho(c,x)\}\,dG_x(c).\nonumber
\end{align}
The first subscript is $\Delta$ and the second indicates whether $C$ is recorded. The densities sum or integrate to one. In particular the event-time subdistribution $\Pr(T\le t,\Delta=1\mid X=x)$ is observed regardless of recording and has density
\begin{equation}\label{new:all-positive-density}
 b_x(t)=f_x(t)\overline G_x(t),\qquad
 \overline G_x(t)=\Pr(C\ge t\mid X=x).
\end{equation}

First consider positive recording depending on $(C,X)$. Conditioning the first line of \eqref{new:four-density} on a recorded $C=c$ gives $f_x(t)/F_x(c)$. Under \eqref{new:working-family},
\[
 \log f_x(t)=z(x)^{\mathsf T}\beta+\log k+(k-1)\log t-\exp(z(x)^{\mathsf T}\beta)t^k.
\]
If two parameter values have the same conditional density on a nonempty interval $(0,c)$, their log-density difference is constant there. Its coefficient of $\log t$ as $t\downarrow0$ first gives equality of $k$, and the coefficient of $t^k$ then gives equality of $z(x)^{\mathsf T}\beta$. Equivalently, $t\partial_t\log f_x(t)\to k-1$ and $\partial_t\log f_x(t)=(k-1)/t-k\exp(z(x)^{\mathsf T}\beta)t^{k-1}$. The positive-definite design moment gives equality of $\beta$. Having identified $f_x$, equation~\eqref{new:all-positive-density} identifies $\overline G_x(t)$ for all $t\in(0,\tau)$; continuity within each fixed interval and one-sided limits identify its interval probabilities and any endpoint atom. Multinomial-logit odds against the reference component identify $\gamma$ by the same design condition. The first line of \eqref{new:four-density} then identifies $e(c,x)$, and the third identifies $\rho(c,x)$, wherever the relevant subdensity is positive. Injectivity of expit and the recording design conditions identify $\xi$ and $\alpha$.

For positive recording depending on $(T,X)$, its probability is itself observed:
\[
 \pi(t,x)=\Pr(M_+=1\mid\Delta=1,T=t,X=x).
\]
It is bounded away from zero by compactness of its coefficients and boundedness of its design. Dividing $p_{11}(t,c\mid x)$ by $\pi(t,x)$ recovers the joint subdensity $f_x(t)g_x(c)1(t\le c)$ of $(T,C)$ with $\Delta=1$. The argument of the preceding paragraph identifies $(\beta,k)$ and then $G$ and $\alpha$, and the observed $\pi$ identifies $\xi$ by the recording design condition. If $C$ is fully recorded among positives, the same argument starts directly from this joint subdensity. For the fixed-$\delta$ extension, at a given $(T=t,\Delta=1,X=x)$ let $A_{t,x}(dc)=\Pr(M_+=1,C\in dc\mid T=t,\Delta=1,X=x)$, let $m_{0,t,x}=\Pr(M_+=0\mid T=t,\Delta=1,X=x)$, and write $b_\xi(t,x)=\xi^{\mathsf T}v(t,x)$. These two recording quantities are observed because $T$ is known for every positive. Logistic selection odds give
\begin{equation}\label{new:fixed-delta-recovery}
 \begin{aligned}
 \exp\{-b_\xi(t,x)\}
 &=\frac{m_{0,t,x}}{\int\exp\{-\delta q(c,x)\}\,A_{t,x}(dc)},\\
 dH_{t,x}(c)&=\left[1+\exp\{-b_\xi(t,x)-\delta q(c,x)\}\right]A_{t,x}(dc).
\end{aligned}
\end{equation}
where $H_{t,x}$ is the full conditional law of $C$ among positives with $(T,X)=(t,x)$. The denominator and numerator are positive under the compact logit model. Thus $b_\xi$, $H_{t,x}$, the joint subdistribution $b_x(t)\,dt\,H_{t,x}(dc)$ and then the remaining coefficients are identified. The design condition identifies $\xi$ from $b_\xi$. This proves global identification for every version used in the theorem.

\subsection{Positive definiteness of information}\label{s:verified-information}
We verify more than global identification. Let $h$ be a parameter direction for which $h^{\mathsf T}s(O)=0$ almost surely. Marginalization preserves the zero directional score. Write $\dot\ell_f=\dot f_x/f_x$ and $\dot\ell_g=\dot g_x/g_x$ for the corresponding directional log derivatives, and define $\dot\ell_e$ analogously. If positive recording is a function of $(C,X)$, the recorded-positive score gives almost surely
\[
 \dot\ell_f(t,x)+\dot\ell_g(c,x)+\dot\ell_e(c,x)=0\qquad (0<t<c).
\]
For almost every $(x,c)$ under the law of $(X,C)$ given $\Delta=1$ and $M_+=1$, $\dot\ell_f(t,x)$ must therefore be constant for almost every $t\in(0,c)$. Its expression is
\begin{equation}\label{new:weibull-direction}
 \dot\ell_f(t,x)=z(x)^{\mathsf T}h_\beta\{1-\exp(z(x)^{\mathsf T}\beta)t^k\}
 +h_k\{k^{-1}+\log t-\exp(z(x)^{\mathsf T}\beta)t^k\log t\}.
\end{equation}
The limit at zero and the nonconstant term $t^k$ give $h_k=0$ and $z(x)^{\mathsf T}h_\beta=0$. Thus $h_\beta=0$. Applying the zero-score condition to the observed marginal \eqref{new:all-positive-density} gives $\dot{\overline G}_x(t)=0$. It follows that all component-probability derivatives vanish. For the reference-category log odds this gives $z(x)^{\mathsf T}h_{\gamma,j}=0$ and hence $h_\gamma=0$. The recorded-positive score now yields $(1-e)v^{\mathsf T}h_\xi=0$, so $h_\xi=0$. Finally the recorded-negative score yields $(1-\rho)r^{\mathsf T}h_\alpha=0$, so $h_\alpha=0$.

For the MAR version, write
\[
 p_{11}(t,c\mid x)=b_x(t)\pi(t,x)\frac{g_x(c)1(t\le c)}{\overline G_x(t)},\qquad
 p_{10}(t\mid x)=b_x(t)\{1-\pi(t,x)\}.
\]Since $\pi$ lies strictly between zero and one, the zero marginal and conditional scores give both $\dot\pi(t,x)=0$ and a zero score for the joint subdensity $f_x(t)g_x(c)1(t\le c)$. Hence $\dot\ell_f(t,x)+\dot\ell_g(c,x)=0$ almost surely on $t<c$. Equation~\eqref{new:weibull-direction} and the remaining steps give zero for every direction coordinate. Full positive recording is the same argument without the Bernoulli factor. For fixed $\delta$, a zero observed directional score gives zero derivatives of $A_{t,x}$ and $m_{0,t,x}$ and of $b_x$. Differentiating \eqref{new:fixed-delta-recovery} yields zero derivatives of $b_\xi$ and $H_{t,x}$. Therefore the joint subdistribution $b_x(t)\,dt\,H_{t,x}(dc)$ has zero derivative, and the preceding Weibull and mixture arguments give zero for all retained parameter directions. Consequently $E\{(h^{\mathsf T}s)^2\}=0$ only for $h=0$, proving that $I$ is positive definite.

The stated design conditions can be checked without evaluating an unknown Fisher matrix. For example, on any censoring interval with positive length, a relation $b_0+b_1c+b_2^{\mathsf T}x=0$ throughout the support first gives $b_1=0$ by varying $c$, and then gives $(b_0,b_2)=0$ from $E(zz^{\mathsf T})>0$. Every interval has positive conditional probability uniformly on the bounded covariate support, so the same argument applies to interval-specific interactions with $z(x)$. With the MAR positive design, $T$ varies on an open interval for every supported $x$, giving the analogous conclusion.

\subsection{Uniformity, local expansion and feasible inference}\label{s:verified-inference-details}
Compact coefficients and bounded designs bound every mixing probability and every modelled recording probability away from zero, and recording probabilities away from one. The Weibull shape lies in a compact subinterval of $(0,\infty)$ with lower endpoint $k_{\min}>0$. The fixed observation support does not depend on parameters. On its positive-density part, the absolute log density and its first three parameter derivatives admit envelopes bounded by constants times finite powers of
\[
 1+|\log t|+|\log(\tau-t)|
\]
for observations of positives, and by constants for observations of negatives. When there is an endpoint atom, the second logarithm can be omitted. To see the endpoint bound without such an atom, the last uniform component has a mixing probability bounded away from zero, so the censoring survival near $\tau$ is bounded above and below by positive constants times $\tau-t$. Derivatives of the log-integral in $p_{10}$ are weighted averages and cumulants of the bounded log derivatives of the mixing probabilities and of $1-e$; the only unbounded event terms are the displayed powers of $\log t$. The envelopes have all the required moments because $f_x(t)$ is bounded near zero by a constant times $t^{k_{\min}-1}$ and the subdensity $b_x$ is bounded near $\tau$, with at least linear decay there in the absence of an endpoint atom. The same argument covers $c_L=0$. A fixed $\delta$ and bounded $q$ only change the recording-probability bounds by finite constants and add no parameter derivatives, so the fixed-offset extension has the same envelopes.

Continuity in the finite-dimensional compact parameter and the integrable log envelope give a uniform law of large numbers. Global identification makes the expected log likelihood uniquely maximal at $\vartheta_0$ by the Kullback--Leibler inequality; continuity and compactness separate its complement outside any fixed neighbourhood. This proves consistency of every approximate maximizer with total log-likelihood deficit $o_p(n)$.

The derivative envelopes justify differentiation under integration, the information identity, quadratic-mean differentiability, and a uniform law for the Hessian near the truth. By positive definiteness and consistency, the truth and the maximizer are in a common interior neighbourhood with probability tending to one. Taylor expansion of the score and the multivariate central limit theorem yield \eqref{new:verified-clt} for an exact maximizer. Local strict concavity and the $o_p(1)$ deficit give an $o_p(n^{-1/2})$ distance from the exact local maximizer, so the same expansion holds for the approximate maximizer in the theorem. The empirical Hessian and score outer products converge by the preceding envelopes. Their sandwich and every smooth delta-method covariance are therefore consistent.

For the empirical bootstrap, the same local Taylor expansion holds conditionally in probability: the conditional score central limit theorem follows from the square-integrable score envelope, and the bootstrapped Hessian converges to $-I$. Thus the bootstrap consistently estimates the distribution of the $\sqrt n$-scaled estimation error for any smooth finite-dimensional function of the coefficients.

The standardization expansion \eqref{new:verified-standardization} follows by expanding the empirical average at $\vartheta_0$. Since $E\{s(O)\mid X\}=0$, its first term is orthogonal to every score coordinate.

For the positive-MAR extension with an arbitrary $\pi(t,x)\ge\epsilon$, fix its true function while varying $(\beta,k,\gamma,\alpha)$. The resulting full observed density is a proper parametric family, and its log likelihood differs from the computable ignorable log likelihood by a term constant in these coefficients. For the retained coefficients, recorded positives have directional score $\dot\ell_f+\dot\ell_g$ on the full support of $(T,C)$ among positives because $\pi\ge\epsilon$, including where $\pi=1$. The information argument and the preceding identification and envelope arguments therefore apply. No integrability condition on $\log(1-\pi)$ is needed because that parameter-constant term cancels from every likelihood ratio. To verify orthogonality to the unknown MAR law, condition within positives on $(T,X)$. For each recording value having positive conditional probability, the conditional mean of the retained score is $\partial\log\{f_x(T)\overline G_x(T)\}$. Its covariance with any mean-zero Bernoulli-recording score is consequently zero. Where $\pi=1$, the recording nuisance score is zero. The kernel of negatives contributes no positive-recording score. This proves the stated inference without fitting a model for $\pi$.

\subsection{Likelihood inference without recording-coefficient bounds}\label{fix:supp-unbounded}
This subsection concerns the continuous-censoring experiment without assessments in Section~\ref{s:sim-design}. All $(T,C)$ pairs of positives are observed. Let $X\in\{0,1\}$, with both probabilities positive, and let $T\mid X=x$ be exponential with rate $\exp(a+\beta x)$. Conditional on $X=x$, the independent censoring time has a density that is constant on each interval of a finite partition of $[c_L,\tau]$, $0\le c_L<\tau<\infty$. Every component has positive probability at the truth. There is no censoring-time atom in this result. Write $\theta$ for the event and censoring-distribution coefficients. Their parameter set $\Theta$ is compact, contains the truth $\theta_0$ in its interior, and bounds the event rates and histogram probabilities away from zero. The three recording coefficients $\alpha=(\alpha_0,\alpha_C,\alpha_X)^{\mathsf T}$ range over all of $\mathbb R^3$; their true value $\alpha^0$ is finite. Thus $\rho_0(c,x)$ is bounded strictly between zero and one on this bounded support.

\begin{lemma}[Tightness of unconstrained recording estimates]\label{fix:alpha-tightness}
Under the preceding conditions, there is a finite constant $R$ such that, with probability tending to one,
\begin{equation}\label{fix:escape-separation}
 \sup_{\theta\in\Theta,\,\|\alpha\|>R}\frac{\ell_n(\theta,\alpha)}n
 <\frac{\ell_n(\theta_0,\alpha^0)}n-1.
\end{equation}
Consequently the likelihood has a finite global maximizer with probability tending to one. Every approximate global maximizer with total log-likelihood deficit $o_p(n)$ is consistent; in particular its recording coefficients are $O_p(1)$. With deficit $o_p(1)$, the joint asymptotic linearity, information-based covariance estimation and whole-individual bootstrap conclusions of Theorem~\ref{new:verified-inference} hold for this model with unrestricted $\alpha$.
\end{lemma}

\begin{proof}
Write $R_i=1(\Delta_i=0,M_i=1)$ and $U_i=1(\Delta_i=0,M_i=0)$, and set $r_x(c)=(1,c,x)^{\mathsf T}$. Apart from the density of $X$, the log likelihood is
\[
 \ell_n(\theta,\alpha)=B_n(\theta)
  +\sum_iR_i\log\operatorname{expit}\{\alpha^{\mathsf T}r_{X_i}(C_i)\}
  +\sum_iU_i\log h_{\theta,\alpha,X_i},
\]
where
\[
 h_{\theta,\alpha,x}
 =\int_{c_L}^{\tau}S_{\theta,x}(c)g_{\theta,x}(c)
       \operatorname{expit}\{-\alpha^{\mathsf T}r_x(c)\}\,dc.
\]
The term $B_n$ contains the joint subdensities of $(T,C)$ for $\Delta=1$ and the recorded-negative factors $S_{\theta,x}g_{\theta,x}$. Every $\alpha$-dependent summand is nonpositive. The exponential rates and histogram densities have finite uniform upper bounds, so $B_n(\theta)/n\le B$ for some finite deterministic $B$, uniformly in the sample and $\theta$. Enlarge $B$ if necessary. The true criterion has finite expectation $L_0$ and satisfies $n^{-1}\ell_n(\theta_0,\alpha^0)\to_p L_0$.

Let $v$ be a unit vector. We construct a neighbourhood $V_v$ on the unit sphere and a finite radius $R_v$ such that the average log likelihood is at most $L_0-3$, uniformly for $\theta\in\Theta$, $\alpha=t w$, $w\in V_v$ and $t>R_v$, on events with probability tending to one.

If $v^{\mathsf T}r_x(c)<0$ somewhere on the support, continuity gives a closed interval $A\subset(c_L,\tau)$, a stratum $x$, and $\eta>0$ on which $v^{\mathsf T}r_x(c)\le-2\eta$. A neighbourhood $V_v$ has $w^{\mathsf T}r_x(c)\le-\eta$ on $A$. The true probability
\[
 p_A=\Pr_0(X=x,\Delta=0,M=1,C\in A)
\]
is positive, since $g_{0,x}$ and $S_{0,x}\rho_0$ are positive there. The corresponding sample frequency is at least $p_A/2$ with probability tending to one. Since $\log\operatorname{expit}(-t\eta)\le-t\eta$, uniformly in this cone,
\[
 n^{-1}\ell_n(\theta,tw)\le B-t\eta p_A/2.
\]
This is below $L_0-3$ for all sufficiently large $t$.

Otherwise $v^{\mathsf T}r_x(c)\ge0$ on the whole support in both strata. At least one stratum $x$ has $v^{\mathsf T}r_x(c)>0$ for Lebesgue-almost every $c\in(c_L,\tau)$: each predictor is affine in $c$, and if both were identically zero, $v$ would be zero. Let $M_g$ uniformly bound $g_{\theta,x}$. For any $\epsilon>0$, a sufficiently small $\eta>0$ makes
\[
 A=\{c:v^{\mathsf T}r_x(c)\ge2\eta\},\qquad
 M_g\,\operatorname{Leb}(A^c)\le\epsilon.
\]
Here $\operatorname{Leb}$ denotes Lebesgue measure. There is a neighbourhood $V_v$ on which $w^{\mathsf T}r_x(c)\ge\eta$ for every $c\in A$. Since $S\le1$,
\[
 h_{\theta,tw,x}\le\epsilon+\exp(-t\eta)
\]
uniformly in $\theta$ and $w\in V_v$. The true probability $p_{U,x}=\Pr_0(X=x,\Delta=0,M=0)$ is positive. Its sample frequency is at least $p_{U,x}/2$ with probability tending to one. Choose $\epsilon<1/4$ so small that $B+(p_{U,x}/2)\log(2\epsilon)<L_0-3$, and then choose $R_v$ with $\exp(-R_v\eta)\le\epsilon$. It follows that
\[
 n^{-1}\ell_n(\theta,tw)
 \le B+(p_{U,x}/2)\log(2\epsilon)<L_0-3.
\]

The unit sphere has a finite cover by these neighbourhoods. Take $R$ larger than the finitely many $R_v$ and $\|\alpha^0\|$. The finitely many required sample-frequency bounds hold jointly with probability tending to one; so does $n^{-1}\ell_n(\theta_0,\alpha^0)>L_0-1$. This proves \eqref{fix:escape-separation}. Continuity on $\Theta\times\{\|\alpha\|\le R\}$ then gives existence of a finite maximizer on this event, and every approximate global maximizer with deficit $o_p(n)$ lies in that compact set with probability tending to one.

On every fixed compact coefficient set, all observed densities are positive on their common supports and their log densities and first three derivatives have bounded envelopes in this exponential model. The conditional density of $T$ given $(C,X)$ among positives identifies the event rates; the censoring subdensity $\{1-S_{\theta,x}(c)\}g_{\theta,x}(c)$ then identifies the histogram probabilities, and the recorded-negative subdensity identifies $\rho_\alpha$. The functions $(1,c,x)$ are linearly independent on the two-stratum continuous support, so $\alpha$ is identified. A uniform law of large numbers and Kullback--Leibler separation on the compact set therefore prove joint consistency. The zero-score-direction argument in the proof of Theorem~\ref{new:verified-inference} proves positive-definite information here. Taylor expansion, the joint score central limit theorem and the local Hessian law yield the stated linear representation and covariance consistency for an exact maximizer. The $o_p(1)$ deficit yields the same first-order expansion for an approximate maximizer by local strict concavity.

For whole-individual resampling, take bootstrap approximate global maximizers whose total bootstrap log-likelihood deficits are $o_{p^*}(1)$ in probability, where $p^*$ denotes the bootstrap law. The finite sample-frequency bounds and the bounded-envelope law hold conditionally in probability because the empirical frequencies converge to their positive population probabilities. The same compact-containment argument applies to bootstrap approximate maximizers. The conditional score central limit theorem and Hessian expansion then give the ordinary bootstrap conclusion. Under known complete recording, the likelihood factors into the censoring likelihood and the usual right-censoring likelihood for $F$. Under known complete missingness among negatives, it reduces to the benchmark likelihood.
\end{proof}

The normal and bootstrap conclusions apply to the fixed-support, interior models of Theorem~\ref{new:verified-inference} and Lemma~\ref{fix:alpha-tightness} under its finite true recording coefficients. Section~\ref{s:positive-early-calibration} constructs regular fixed-time calibration from a known early follow-up bound and recorded endpoint pairs. These results give inference for coefficients and any fixed finite collection of time points.

\subsection{Unbounded nuisance coefficients with finite covariate support}\label{s:finiteX-unbounded}
Corollary~\ref{s:finiteX-ridge-corollary} extends the tightness argument of Section~\ref{fix:supp-unbounded} to unbounded censoring-mixture coefficients and a nuisance penalty with a bounded multiplier.
\begin{corollary}\label{s:finiteX-ridge-corollary}
Suppose every positive has an observed $(T,C)$ pair and $X$ takes finitely many values of positive probability, and $E\{z(X)z(X)^{\mathsf T}\}$ is positive definite. Use the Weibull and fixed-component censoring family of \eqref{new:working-family}, with a nondegenerate continuous partition and an optional fixed atom at $\tau$, and recording logit $\alpha_0+\alpha_C C/\tau+\alpha_X^{\mathsf T}X$. Assume correct specification and $T\perp C\mid X$. In this corollary write $\theta=(\beta,k)$ for the event coefficients. Keep these coefficients in a compact set with the truth in its interior and shape bounded away from zero; allow all censoring and recording coefficients to range over Euclidean space, with finite true values. Write $p_{\theta,\gamma,\alpha}$ for the observed density with the covariate probabilities held fixed and $\ell_n$ for its log likelihood; parameter-free covariate factors may be suppressed. The notation $\|\cdot\|$ denotes the Euclidean norm after stacking coefficient vectors. For a bounded sequence $\epsilon_n\ge0$, maximize
\[
 \ell_n(\theta,\gamma,\alpha)
 -\frac{\epsilon_n}{2}(\|\gamma\|^2+\|\alpha\|^2).
\]
Every approximate global maximizer with objective deficit $o_p(n)$ is tight and consistent. With deficit $o_p(1)$, the asymptotic linearity, nuisance-adjusted covariance estimation and whole-individual bootstrap conclusions of Theorem~\ref{new:verified-inference} apply. For bootstrap approximate maximizers, assume that the conditional objective deficit is $o_{p^*}(1)$ in probability. Sample standardization of nuisance covariates preserves these conclusions when the nuisance coefficients are expressed in the original coordinates.
\end{corollary}
\begin{proof}
Every covariate--censoring-component cell has positive event probability. The minimum of their finitely many empirical frequencies is therefore eventually bounded below. Full rank of $z$ gives a constant $b>0$ such that
$\min_{x,j}\log g_j(x;\gamma)\le-b\|\gamma\|$.
All remaining log-likelihood terms have a square-integrable upper envelope, uniformly over the compact event coefficients and all recording coefficients. Hence
$n^{-1}\ell_n\le B_n-b'\|\gamma\|$, where $b'>0$ and $B_n$ is an empirical upper-envelope mean that converges to a finite constant by the strong law. Comparison with the finite true criterion confines $\gamma$ to a fixed compact set with probability tending to one. The nonnegative penalty strengthens this bound and is $O(1)$ at the truth.

For $\alpha$, take any diverging sequence and extract $\alpha/\|\alpha\|\to v\ne0$. Full rank and continuous censoring support give an interval of positive measure in some covariate stratum where $v^{\mathsf T}(1,c/\tau,x^{\mathsf T})^{\mathsf T}$ has a fixed nonzero sign. Recording probabilities therefore converge to zero or one there. Within each stratum they are bounded monotone functions of $c$; Helly selection and convergence at the optional atom give a compact closure in $L^1$ of the fixed censoring dominating measure. The corresponding observed densities converge in $L^1$. On the resulting compact event and censoring parameter sets, define
\[
 \mathcal E_R=\overline{\{p_{\theta,\gamma,\alpha}:\|\alpha\|>R\}},\qquad
 \mathcal E_\infty=\bigcap_{R>0}\mathcal E_R,
\]
where closure is in $L^1$ of the observed data dominating measure. Each $\mathcal E_R$ is compact, so the nested intersection $\mathcal E_\infty$ is compact. No escaping limit equals the true law: equality of the event-pair laws first identifies $(\theta,\gamma)$, and equality of the recorded-negative density then identifies the effective recording probability, which is strictly between zero and one at the truth. Thus $\mathcal E_\infty$ is separated from the truth in Hellinger distance. Nested compactness gives the same positive separation outside a sufficiently large fixed radius.

The log likelihood has an integrable upper envelope. At continuity points of a limiting monotone recording function, evaluation is continuous under this compactification; the atom coordinate is controlled separately. When a limiting density vanishes, log densities can first be truncated below. Local upper envelopes and a finite-cover Wald argument then give a uniform likelihood gap over the escape set. This proves tightness of $\alpha$. On the resulting compact parameter set, identification and the uniform law give consistency. The penalty has $O(1)$ derivatives locally, so its score is negligible after division by $\sqrt n$. The local likelihood and bootstrap expansions of Theorem~\ref{new:verified-inference} follow. The same finite-cover argument applies conditionally to whole-individual resamples. Sample standardization is an invertible nuisance-coordinate transformation converging to a nonsingular limit; its penalty and local derivatives remain $O_p(1)$.
\end{proof}

\section{Information supplied by the remaining records}\label{s:information-proof}

\subsection{Proof of the information formula with unknown recording coefficients}\label{new:supp-information}
Conditional normalization of $K$ gives $E(u_\theta\mid Z)=E(u_\alpha\mid Z)=0$. Hence the score of $W$ is $(s_Z+u_\theta,u_\alpha)$, and its information is
\[
 \begin{pmatrix}
 I_Z+J_{\theta\theta}&J_{\theta\alpha}\\
 J_{\alpha\theta}&J_{\alpha\alpha}
 \end{pmatrix}.
\]
The positive-pair and positive-marginal score arguments in Supplementary Section~\ref{s:verified-information} give positive definiteness of $I_Z$ for the shared coefficients. The recorded-negative score and the almost-sure design rank give positive definiteness of $J_{\alpha\alpha}$. The Schur complement after profiling $\alpha$ is $I_Z+D$. The residual
\[
 u_\theta^\perp=u_\theta-J_{\theta\alpha}J_{\alpha\alpha}^{-1}u_\alpha
\]
has covariance $D$, proving $D\succeq0$. Block inversion gives the $(\theta,\theta)$ covariance block $(I_Z+D)^{-1}$. $\theta$ includes the nuisance coefficients of the censoring distribution and of any fitted recording model for positives. In both experiments we estimate these nuisance coefficients jointly with the other components.

For any gradient $d$, put $A=I_Z^{-1/2}DI_Z^{-1/2}$ and $y=I_Z^{-1/2}d$. Let $\mathrm{Id}$ denote the identity matrix of the same dimension as $I_Z$. Then
\[
 d^{\mathsf T}\{I_Z^{-1}-(I_Z+D)^{-1}\}d
 =y^{\mathsf T}\{\mathrm{Id}-(\mathrm{Id}+A)^{-1}\}y\ge0.
\]
Diagonalizing $A$ shows that equality holds exactly when $Ay=0$, equivalently $D^{1/2}I_Z^{-1}d=0$. For a population-standardized target, the extra variance from estimating the distribution of $X$ is the same in both experiments and is orthogonal to the conditional scores, so this comparison remains valid.

If recording is known, its score coordinates are absent and the increment is $J_{\theta\theta}$. For an unrestricted recording mechanism, replace the finite-dimensional span of $u_\alpha$ by its closed nuisance-score space. Under the conditions for unrestricted recording in Section~\ref{b:variance-bounds} and Section~\ref{s:projection-proof}, the conditional score $u_\theta$ lies in that space, its residual is zero and there is no first-order increment. These are different recording-information assumptions within the same factorization, not different estimands.

\subsection{A criterion in terms of the recording design}\label{s:recording-score-criterion}
With no assessments, conditional on $X=x$ and $\Delta=0$, write $H_{0,\theta}$ for the distribution of $C$ and $b_\theta$ for its score. A recorded time has subdistribution $\rho_\alpha\,dH_{0,\theta}$, with $0<\rho_\alpha<1$. Its directional score for $\theta$ along $v_h=I_Z^{-1}d$ is $v_h^{\mathsf T}b_\theta$, and its directional score for a logistic recording coefficient along $a$ is $(1-\rho_\alpha)a^{\mathsf T}r$. By Proposition~\ref{new:profile-information} equality of the target bounds means that $v_h^{\mathsf T}u_\theta=a^{\mathsf T}u_\alpha$ almost surely for some common $a$. This requires equality of the two displayed functions on the recorded subdistribution. Conversely, each conditional score integrates to zero over the recorded times and the single missing outcome. Equality on the recorded times therefore gives equality at the missing outcome wherever it has positive conditional probability. Among positives both conditional scores are zero. This proves sufficiency. A known offset in the recording log odds gives the same criterion.

\subsection{Two censoring times}\label{s:two-time-information}
In the example following Proposition~\ref{new:profile-information}, the analysis endpoint is 4. By independence of $T$ and $C$, the three cells of positives have probabilities $ag$, $a(1-g)$ and $b(1-g)$. Within each cell $T$ is uniform on its interval, so positives contribute to the likelihood only through the counts in these cells. Set $w_2=(1-a)g$ and $w_4=(1-a-b)(1-g)$. The cell of negatives in the reduced observation has mass $w_2+w_4$. The augmented observation divides it into masses
\[
 w_2 r_2,\quad w_4 r_4,\quad w_2(1-r_2)+w_4(1-r_4),
\]
where $r_j$ is the recording probability of negatives at time $j$. At the stated truth and $r_2=r_4=1/2$ these masses are $0.16,0.15,0.31$. For each model let $p_k$ be its cell probabilities, $\gamma$ the vector of free coefficients and $d_h=\partial_\gamma h$. Direct evaluation gives
\[
 V_h=d_h^{\mathsf T}
 \left(\sum_k\frac{(\partial_\gamma p_k)(\partial_\gamma p_k)^{\mathsf T}}{p_k}\right)^{-1}d_h .
\]
For $h=a$, separating the indicator $T\le1$ from the conditional law of later events and parameterizing the latter by $b/(1-a)$ yields $V_h=a(1-a)=4/25$. For $h=a+b$, the four-cell benchmark likelihood gives $3/4$. In the six-cell likelihood the result is $3/4$ when both $r_j$ are free and $41/96$ when a common recording probability is estimated or known. For a time-dependent design take $r_2=1/2$, $r_4=2/3$ and a specified odds ratio of 2. For $h=a+b$ the bounds with an estimated logit intercept and with known probabilities are respectively $1851/4496$ and $171/416$. Two unrestricted recording probabilities again give $3/4$. Each comparison holds the event, censoring and recording probabilities fixed while changing the available records or the restrictions used in estimation.

\subsection{Projection identity and the unrestricted-recording equality}\label{s:projection-proof}
Let $Z$ be the reduced observation consisting of $X$, the cohort status and, for a positive, the event records, including any indicator of whether an event pair is complete, and let $W$ add $(M,MC)$ for negatives. For an observation experiment $j$, write $\mathcal T_j$ for its closed score tangent space and $\varphi_j$ for the efficient influence function of a common pathwise-differentiable target. Along a regular submodel with augmented score $s_W$, the reduced score is $s_Z=E(s_W\mid Z)$. Hence
\[
 \dot\theta=E\{\varphi_Z(Z)s_Z(Z)\}=E\{\varphi_Z(Z)s_W(W)\},
\]
where $\dot\theta$ is the derivative of the target along the submodel. Thus $\varphi_Z(Z)$ is also an influence function in the augmented experiment. Orthogonal projection gives $\varphi_W=\Pi_{\mathcal T_W}\varphi_Z$ and
\[
 V_Z-V_W=E\{(\varphi_Z-\varphi_W)(\varphi_Z-\varphi_W)^{\mathsf T}\}\succeq0.
\]
For a scalar contrast, strict improvement holds exactly when its projection residual has positive variance. For the same target at the same joint distribution, we compare the efficiency bound $V_Z$ from observing $Z$ with the efficiency bound $V_W$ from observing $W$.

Write $p(x)=\Pr(\Delta=1\mid X=x)$ and $p_u(x)$ for its value along a path through $u=0$. For strata with $p(x)<1$, let $H_{0,x}$ be the censoring-time law of negatives. Suppose $\rho$ is unrestricted apart from $0\le\rho\le1$, and $\rho\le1-\epsilon$ almost everywhere for a fixed $\epsilon>0$. Consider a reduced regular submodel whose $H_{0,u,x}$ is equivalent to $H_{0,x}$ and whose density ratio tends to one uniformly over the joint support of $(C,X)$ among negatives. Define
\[
 \rho_u(c,x)=\rho(c,x)\frac{dH_{0,x}}{dH_{0,u,x}}(c).
\]
For sufficiently small $|u|$ this remains a probability and $\rho_udH_{0,u,x}=\rho dH_{0,x}$. The conditional law of the extra recording observation given $Z$ is therefore unchanged. The augmented score of this compensating submodel equals its reduced score. If these submodels generate a dense subset of the reduced tangent space, $\varphi_Z\in\mathcal T_W$, so $\varphi_W=\varphi_Z$ and $V_W=V_Z$. For the unnormalized density $h_x(c)=S_x(c)g_x(c)$ of negatives, the same construction is
\[
 \rho_u(c,x)=\rho(c,x)\frac{h_x(c)}{h_{x,u}(c)}\frac{1-p_u(x)}{1-p(x)}.
\]
The final factor converts the ratio of the unnormalized densities into the ratio of the conditional densities among negatives. Compatibility constraints can nevertheless be active in finite samples or when the recording probability reaches one.

Here is a sufficient class of compensating paths for unrestricted recording. Suppose all positive pairs are available and the reduced tangent space is generated by observation of dominated paths of the product law $dP_X\,dF_x\,dG_x$. For bounded conditionally centred scores $a_T(t,x)$ and $a_C(c,x)$, tilt $dF_x$ and $dG_x$ by $1+u a_T$ and $1+u a_C$, respectively. On the support of $H_{0,x}$ put
\[
 A_u(c,x)=(1+u a_C(c,x))
      [1+u E\{a_T(T,x)\mid T>c,X=x\}].
\]
Then $dH_{0,u,x}/dH_{0,x}=A_u/\int A_u\,dH_{0,x}$. Boundedness gives uniform convergence of this ratio to one on the support of $C$ among negatives. If $\rho\le1-\epsilon$ for some $\epsilon>0$, multiplying $\rho$ by the reciprocal ratio preserves the conditional recording law and stays in $[0,1]$ for small $|u|$, including on sets where $\rho=0$. Perturbations of $P_X$ leave the conditional kernel unchanged. Truncation followed by conditional centring approximates each square-integrable product-law score by bounded scores. Conditional expectation given $Z$ contracts the $L^2$ norm, so the observed scores of the constructed paths are dense in the specified reduced tangent space. The argument above then gives equality of the efficiency bounds.

A finite-support case gives a direct check of the tangent-space condition. Suppose $X$ has finitely many strata and $C$ has fixed finite support in each. In a smooth finite-dimensional family for the reduced observation, suppose that every cell mass $S_x(c_j)G_x(\{c_j\})$ of negatives is nonzero at the truth and continuous in the parameters. Along any regular parameter path the normalized cell masses $H_{0,u,x}(\{c_j\})$ then converge to positive limits, uniformly over the finitely many cells. Hence the compensating probabilities above are valid along every such path when $\max_{x,j}\rho(c_j,x)<1$. Every reduced score in this family lifts to an augmented score of the same value, which proves equality of the bounds in this case.

\subsection{Known recording designs}\label{s:known-recording-proof}
Let a finite-dimensional vector $\zeta$ index $F$ and $G$, including any nuisance parameters, and suppose $\rho(c,x)$ is known. Write
\[
 b_\zeta(c,x)=\partial_\zeta\log dH_{0,\zeta}(c\mid x),\quad
 \eta_\zeta(x)=\int\rho\,dH_{0,\zeta},\quad
 m_\zeta(x)=\int\rho b_\zeta\,dH_{0,\zeta}.
\]
Under the known-recording assumptions of Section~\ref{b:variance-bounds}, for a negative the additional score is $Mb_\zeta(C,X)-(1-M)m_\zeta(X)/(1-\eta_\zeta(X))$. It has conditional mean zero given $Z$, so it is orthogonal to the reduced score. Assuming differentiation under the integral and finite information,
\begin{align*}
 I_W&=I_Z+J,\\
 J&=E\left[(1-p(X))\left\{\int\rho b_\zeta b_\zeta^{\mathsf T}dH_{0,\zeta}
 +\frac{m_\zeta(X)m_\zeta(X)^{\mathsf T}}{1-\eta_\zeta(X)}\right\}\right]\succeq0.
\end{align*}
For positive-definite $I_Z$, the inverse-information difference is $I_Z^{-1}-(I_Z+J)^{-1}$. Its contrast in direction $d$ is strictly positive exactly when $J^{1/2}I_Z^{-1}d\ne0$. If $\rho(c,x)=\rho(x)$, then $m_\zeta=0$ because $\int b_\zeta dH_{0,\zeta}=0$. Even if $\rho(x)$ is unknown, its score $(M-\rho(X))\omega(X)$, with $\omega(X)$ the derivative of $\operatorname{logit}\rho(X)$ along a path, is orthogonal to the additional score $Mb_\zeta(C,X)$ and to the reduced score, so estimating $\rho(x)$ does not remove this information increment.

\subsection{Information under known, estimated and unrestricted recording}\label{v8:information-scope}
In the model of Proposition~\ref{new:profile-information}, at the same joint distribution, the information increments under known recording and unknown structured recording satisfy
\[
 0\preceq D_{\rm unknown}
 =J_{\theta\theta}-J_{\theta\alpha}J_{\alpha\alpha}^{-1}J_{\alpha\theta}
 \preceq J_{\theta\theta}=D_{\rm known}.
\]
The subtraction accounts for estimating the recording coefficients. With an unrestricted recording nuisance space satisfying the compensation condition in Section~\ref{s:projection-proof}, its projection absorbs the additional score and the increment is zero. Fixed censoring atoms cause no change to the argument when the Radon--Nikodym ratios use the common dominating measure and satisfy the same uniform-ratio condition. Moving support points or active recording boundaries require their own local analysis. Section~\ref{new:supp-information} proves the structured-recording result.

\subsection{A vanishing fraction of missing censoring times}\label{s:vanishing-missingness}
For a triangular array, let the estimating equation with all censoring times of negatives recorded be $\Psi_n(\theta)=n^{-1}\sum_i\psi_i(\theta)=0$. Suppose only the score terms of $k_n$ negatives are removed, giving $\Psi_n^*$, and that the scores and first derivatives are uniformly bounded in a neighbourhood of the truth. Then, with both suprema taken over this neighbourhood,
\[
 \sup_\theta\|\Psi_n^*(\theta)-\Psi_n(\theta)\|=O_p(k_n/n),\qquad
 \sup_\theta\|\dot\Psi_n^*(\theta)-\dot\Psi_n(\theta)\|=O_p(k_n/n).
\]
Let $\widetilde\theta_n$ and $\widehat\theta^*_n$ be local solutions of $\Psi_n=0$ and $\Psi_n^*=0$, respectively. If both local solutions are consistent and the averaged Jacobian converges to a nonsingular matrix, an integral mean-value expansion gives $\widehat\theta^*_n-\widetilde\theta_n=O_p(k_n/n)$. In particular, $k_n=o_p(\sqrt n)$ yields first-order equivalence. This $O_p(k_n/n)$ bound uses no independence assumption for which negatives are missing. It concerns a vanishing fraction of missing censoring times and this omitted-score estimator; a fixed nonzero missingness fraction is analysed through the observed data likelihood.

\section{Censoring times of positives may also be missing}\label{s:positive-proof}

\subsection{Relative-distribution preservation and absolute-scale identification}\label{s:positive-identification-proof}
Use the continuity and follow-up support conditions of Section~\ref{b:positive}. Retain the event time $T$ of every positive and the original PN labels. Let $M_+$ indicate whether the censoring time of a positive is recorded. Suppose, conditionally on $X=x$, $\Pr(M_+=1\mid\Delta=1,T=t,C=c,X=x)=\eta_+(c,x)$ for $t\le c$, and the recorded-positive censoring times have upper endpoint $\tau_x$. For a positive, the probability of recording the censoring time may depend on that positive's values of $C$ and $X$. In addition to $T\perp C\mid X$, we require this probability to be constant across values $t\le c$ of $T$ at fixed $(C,X)=(c,x)$.

The recorded-positive joint submeasure is $\eta_+(c,x)\mathbf1(t\le c)dF_x(t)dG_x(c)$. Conditioning on $C=c$ cancels $\eta_+(c,x)dG_x(c)$ and gives $F_x(t)/F_x(c)$ for $t\le c$. Write $a_x=F_x(\tau_x)$ and $R_x=F_x/a_x$. The support argument in Section~\ref{s:reconstruction-proof} identifies $R_x$. The event times of all positives identify
\[
 B_x(t)=\Pr(\Delta=1,T\le t\mid X=x).
\]
Suppress $x$ and put $c_* =\inf\{t\in[0,\tau]:R(t)>0\}$ and $Q(u)=\Pr(C\ge u)$. Under conditional independence,
\[
 B(t)=a\int_{(c_*,t]}Q(u)dR(u).
\]
Continuity gives $F(c_*)=0$. The assumption $F(C)>0$ almost surely gives $\Pr(C>c_*)=1$, so $Q(u)\to1$ as $u\downarrow c_*$. For $R(t)>0$,
\[
 Q(t)\le\frac{B(t)}{aR(t)}\le1.
\]
It follows that $a=\lim_{t\downarrow c_*:\,R(t)>0}B(t)/R(t)=\sup_{t\in[0,\tau],\,R(t)>0}B(t)/R(t)$ and $F=aR$. The negative recording mechanism does not enter the argument.

\subsection{Why the event times of all positives are retained}\label{v8:all-positive-times}
The requirement to retain the event time of every positive becomes consequential when censoring times of positives are missing. The following two models satisfy the recording condition in \eqref{b:positivecondition} but become observationally equivalent if the event times of unrecorded positives are also removed. On $[0,1]$ set $F_a(t)=at$, attach a continuous tail of mass $1-a$ beyond one, and independently let $C$ equal $1/2$ or one with probabilities $g$ and $1-g$. Record censoring times of positives with probability $\eta_+(C)$; all censoring times of negatives are absent. Compare
\[
\begin{array}{@{}l@{\qquad}c@{\qquad}c@{\qquad}c@{\qquad}c@{}}\toprule
 &a&g&\eta_+(1/2)&\eta_+(1)\\\midrule
 A&0.4&0.5&0.25&0.25\\
 B&0.5&0.8&0.125&0.5\\\bottomrule
\end{array}
\]
Both models give $p=a(1-g/2)=0.3$ and recorded-positive subdensities
\[
 \Pr(\Delta=1,M_+=1,T\in dt,C=c)
 =0.05\,1(0<t<c)\,dt,\qquad c\in\{1/2,1\}.
\]
Their recorded-positive probability is $0.075$, unrecorded-positive probability $0.225$, and probability of being negative $0.7$. Hence the status, recording indicators and recorded pairs have identical laws, despite $F_A(1)=0.4$ and $F_B(1)=0.5$. Retaining the event times of all positives distinguishes the models: for $0<t<1/2$, the density of the observable event-time subdistribution is $B'(t)=a$. This is the information used to recover the probability scale in \eqref{b:leftscale}.

\subsection{Regular fixed-time calibration and its covariance}\label{s:positive-early-calibration}
Work within a fixed covariate stratum. Suppose a known design bound $C\ge c_0>c_*$ holds almost surely, and choose a known $s\le c_0$ with $R(s)>0$. Then $Q(u)=1$ for $u\le s$ and $a=B(s)/R(s)$. If $\widehat B(s)$ and $\widehat R$ are jointly asymptotically linear on the same cohort, with influence functions $\varphi_B(s;O)=\Delta\mathbf1(T\le s)-B(s)$ and $\varphi_R(t;O)$, the ratio and product rules give
\[
 \varphi_a(O)=\frac{\varphi_B(s;O)-a\varphi_R(s;O)}{R(s)},\qquad
 \varphi_F(t;O)=R(t)\varphi_a(O)+a\varphi_R(t;O).
\]
For an explicit construction assume $p_\tau=\Pr(\Delta=1,M_+=1,C=\tau)>0$. The recording condition gives $\Pr(T\le t\mid\Delta=1,M_+=1,C=\tau)=R(t)$, and the empirical distribution of $T$ among recorded endpoint pairs has $\varphi_R(t;O)=\Delta M_+\mathbf1(C=\tau)\{\mathbf1(T\le t)-R(t)\}/p_\tau$. Its bounded indicator class, the positive denominator and $R(s)>0$ justify consistent empirical covariance estimation and a bootstrap that resamples individuals from the full cohort by the functional delta method. Neither the value of $\eta_+(\tau)$ nor a recording probability of negatives is needed. A sample minimum of recorded censoring times is not by itself a population design bound. The unrestricted left-endpoint identification formula alone does not give this regular expansion.

For a stratum with $\Pr(X=x)>0$, the preceding influence functions are conditional on $X=x$. Multiplication by $\mathbf1(X=x)/\Pr(X=x)$ gives their full-cohort versions.

\subsection{Known recording probabilities and missingness at random among positives}\label{s:positive-mar-proof}
If $\eta_+(c,x)>0$ is known on the full censoring-time support, iterated expectation gives
\[
 E\left\{\left.\frac{\Delta M_+}{\eta_+(C,X)R(C\mid X)}\right|X=x\right\}
 =\int\frac{F_x(c)}{R_x(c)}dG_x(c)=a_x.
\]
Alternatively, suppose auxiliary information $V$ is observed for every positive and $M_+\perp C\mid(\Delta=1,T,X,V)$ with $\pi(T,X,V)=\Pr(M_+=1\mid\Delta=1,T,X,V)>0$. For every integrable $h$,
\[
 E\{M_+h(T,C,X,V)/\pi(T,X,V)\mid\Delta=1\}
 =E\{h(T,C,X,V)\mid\Delta=1\}.
\]
The joint law of $(T,C,X,V)$ among positives is recovered by inverse probability weighting, after which the reconstruction in Section~\ref{s:reconstruction-proof} applies. Here recording may depend on $T$; its independence from missing $C$ conditional on the observed variables is the alternative missing-at-random (MAR) condition within positives. No MAR assumption is imposed on censoring times of negatives. When MAR holds given $(\Delta=1,T,X)$ alone and the positive-recording parameters are variation-independent of the parameters in the remaining likelihood factors, omit the recording factor; a positive with missing $C$ then contributes $dF_x(T)\Pr(C\ge T\mid X=x)$.

\section{Simulation comparisons and numerical validation}\label{supp:missingness-sweep}
\subsection{Comparison with weighting and imputation}\label{s:recording-comparison}
We generate $X\sim\operatorname{Bernoulli}(1/2)$ and independent event and censoring times given $X$. The event-time distribution is exponential, with rates 0.7 at $X=0$ and 1.12 at $X=1$. The censoring distribution is a mixture of uniforms on $I_1=[0.01,0.05)$, $I_2=[0.05,0.88)$ and $I_3=[0.88,1]$, with mixing probabilities $(0.52,0.18,0.30)$ at $X=0$ and $(0.55,0.15,0.30)$ at $X=1$. Let $J$ denote the censoring component. Every positive contributes its pair $(T,C)$. Every negative contributes an assessment indicator $B$, with $B=0$ for $J=1$ and $\Pr(B=1\mid C,J=j,X,\Delta=0)=0.4$ for $j=2,3$. Thus $B=1$ establishes $C\ge0.05$. We retain $B$ when the precise time is missing. In expectation the shortest component accounts for 53.5\% of censoring times and 6.1\% of observed event pairs.

Let $v_j$ be the midpoint of $I_j$ centered at the midpoint of $I_1$ and divided by the difference between the midpoints of $I_3$ and $I_1$. For negatives, the recording probability is
\[
 \Pr(M=1\mid C,X=x,B=b,J=j,\Delta=0)
 =\operatorname{expit}(a_{xb}+s_x v_j).
\]
We set $s_0=0$. At $X=1$, we set $s_1=\log 12$ or $s_1=\log 24$, giving two intensities of preferential recording of longer follow-up. The four intercepts $a_{xb}$ are calibrated separately in each setting. The missingness probabilities at $(x,b)=(0,0),(0,1),(1,0),(1,1)$ are $0.60,0.40,0.60,0.40$ in both settings. The same complete cohort, assessments and recording uniforms are used in both settings within each replication. We use 1000 replications at each of $n=400,800,1600$. The targets are $\beta=\log(1.12/0.7)$ and $\{F_0(0.6)+F_1(0.6)\}/2$.

All estimators use an exponential proportional hazards model with separate rates for the two $X$ strata. Complete case analysis uses event times and recorded censoring times of negatives. Inverse probability weighting estimates $\Pr(M=1\mid X,B,\Delta=0)$ by the recorded proportion in each assessment stratum within $X$. It assigns the reciprocal weight to negatives with recorded $C$ and unit weight to positives. Imputation fits a separate mixture for each $(X,B)$ among negatives with recorded $C$, with freely estimated mixing probabilities on the admissible intervals. Within $I_j$, we fit the density proportional to $\exp(-l_x c)$, pooling the recorded censoring times of negatives over intervals and assessment categories within $X=x$. This conditional density family contains the generating within-interval law, with $l_x$ equal to the event rate at $X=x$. Imputation averages the complete data score over the fitted distribution of missing times. For each $X$ stratum the exponential complete data score depends linearly on total exposure. Evaluating the score at the conditional mean exposure yields the same first-order expansion as averaging estimates over infinitely many completed datasets. The conditional variance of average imputed exposure is of order $n^{-1}$ by bounded support, and the estimate is a smooth function of exposure.

With the empirical recording proportion $\widehat p_{xb}$, an augmented weighting score with augmentation constant within each $(x,b)$ cell gives the same estimate as weighting. Its correction sums to zero because $\sum_{i:\Delta_i=0,X_i=x,B_i=b}(1-M_i/\widehat p_{xb})=0$.

The two likelihoods estimate the six event and censoring parameters from the observed data. In addition, the proposed likelihood estimates the assessment probability on $I_2\cup I_3$, all four recording intercepts and both recording slopes. We use a 16-point Gauss--Legendre rule per interval. Each likelihood fit uses a fixed ridge penalty $0.01\|\nu\|^2/2$ on the total log likelihood, where $\nu$ is the vector of nuisance coefficients. The bias from the penalty is asymptotically negligible because its score divided by $\sqrt n$ converges to zero. In the empirical sandwich, we differentiate the penalized score and use the variation of the individual likelihood scores. The terms for negatives with recorded and missing $C$ at $B=b$ are $S_x(c)dG_x(c)q_{bj}\rho_{xbj}$ and $\sum_j g_{xj}\overline{S}_{xj}q_{bj}(1-\rho_{xbj})$, where $j$ indexes the interval of $c$, $q_{bj}$ is the probability of $B=b$ in interval $j$, $\rho_{xbj}$ is its recording probability, $g_{xj}=\Pr(C\in I_j\mid X=x)$ and $\overline{S}_{xj}=|I_j|^{-1}\int_{I_j}S_x(c)\,dc$. The Li--Qin-type fit uses the positive records and integrates the likelihood contribution of negatives over the full support, using the event status of the full cohort.

Since $C\ge0.01$, $\Pr(\Delta=1,T\le0.01\mid X=x)=F_x(0.01)$. Under the exponential model, the event rate at $X=x$ is $-\log\{1-F_x(0.01)\}/0.01$, a smooth function of this probability. The mass of positives with $C\in I_j$ is then $g_{xj}(1-\overline{S}_{xj})$, which determines each $g_{xj}$. The cohort probability of negatives with $B=1$, conditional on $X=x$, equals the assessment probability times $\sum_{j\ge2} g_{xj}\overline{S}_{xj}$. This identifies the assessment probability with positive denominator. On each supported cell, dividing $\Pr(\Delta=0,M=1,B=b,J=j\mid X=x)$ by $g_{xj}\overline{S}_{xj}q_{bj}$ gives $\rho_{xbj}$. Since each $(x,b)$ has positive probability on at least two intervals, the recording intercepts and slopes are locally recovered because the logit design on the supported cells has full column rank. Each operation is smooth at the generating parameters. This reconstruction establishes local full rank for the 13-parameter likelihood with assessments. The tightness results in Sections~\ref{fix:supp-unbounded} and~\ref{s:finiteX-unbounded} concern separate models with recording logits linear in $C$ and $X$. Here the log rates are optimized over $[-9,3]$ and the nuisance coefficients over $[-16,16]$. We compute the empirical-score sandwich for the likelihoods, and the complete data score for complete case analysis. The variance for weighting and imputation includes estimation of the recording proportions, mixture weights and tilts used by each method. The risk intervals use a logit transformation. We retain every point estimate in the mean squared error (MSE). A likelihood interval counts as uncovered if a coefficient is within $10^{-5}$ of a bound, the smallest eigenvalue of the negative penalized log-likelihood Hessian is at most $10^{-8}$, or the largest absolute component of the summed penalized score is at least 0.005.

We estimate each MSE by averaging squared errors across replications. Write $U_i$ and $V_i$ for the squared errors of the proposed and comparison estimators on replication $i$, respectively. The reported MSE ratio for the comparison estimator is $\bar V/\bar U$. Its log has a Monte Carlo standard error given by the empirical standard deviation of $V_i/\bar V-U_i/\bar U$ divided by the square root of the number of replications. We exponentiate the endpoints of the normal interval on the log scale. The proposed estimator's ratio is one by construction. Table~\ref{s:recording-comparison-table} reports the ratios, bias and coverage. The replication output gives the absolute MSEs and paired Monte Carlo intervals for the ratios.

At each generating law we also integrated the outer products of the unpenalized likelihood scores over all observations, treating every fitted parameter as unknown. For target gradient $d$ and expected information $I$, the variance bound per unit of $1/n$ is $d^{\mathsf T}I^{-1}d$. At recording odds ratios 12 and 24, respectively, the ratios of the variance bound for the benchmark to that for the proposed likelihood are 3.15 and 3.17 for the log hazard ratio and 1.74 and 2.16 for standardized risk. Increasing the Gauss--Legendre order from 24 to 48 preserves these values.

\begin{table}[tbp]\centering\footnotesize\setlength{\tabcolsep}{3.5pt}
\caption{Bias, MSE ratio and 95\% confidence interval coverage in the two nonrandom recording settings. Each MSE ratio uses the proposed estimator's MSE as its denominator within the same setting and target. Risk bias is in percentage points. All 1000 point estimates enter MSE. Intervals failing numerical checks count as uncovered. IPW, inverse probability weighting.}\label{s:recording-comparison-table}
\begin{tabular}{@{}rllrrrrrr@{}}\toprule
 & & & \multicolumn{3}{c}{Log hazard ratio} & \multicolumn{3}{c}{Standardized risk}\\
\cmidrule(lr){4-6}\cmidrule(lr){7-9}
$n$ & Recording odds ratio & Method & Bias & MSE ratio & Coverage (\%) & Bias & MSE ratio & Coverage (\%)\\\midrule
400 & 12 & Complete case & -0.277 & 1.62 & 71.0 & 11.80 & 5.86 & 10.0\\
 &  & IPW & -0.282 & 1.87 & 76.0 & -4.35 & 1.21 & 75.2\\
 &  & Multiple imputation & -0.282 & 1.87 & 75.7 & -4.36 & 1.21 & 75.5\\
 &  & Li--Qin-type & 0.028 & 3.56 & 88.9 & -0.25 & 1.95 & 91.5\\
 &  & Proposed & -0.012 & 1.00 & 95.2 & -0.99 & 1.00 & 93.2\\
\addlinespace[3pt]
400 & 24 & Complete case & -0.306 & 1.82 & 66.6 & 11.28 & 5.44 & 13.0\\
 &  & IPW & -0.324 & 2.18 & 70.2 & -4.98 & 1.43 & 69.2\\
 &  & Multiple imputation & -0.324 & 2.18 & 70.0 & -4.99 & 1.43 & 69.1\\
 &  & Li--Qin-type & 0.028 & 3.51 & 88.9 & -0.25 & 1.96 & 91.5\\
 &  & Proposed & -0.015 & 1.00 & 94.9 & -1.18 & 1.00 & 93.0\\
\addlinespace[3pt]
800 & 12 & Complete case & -0.285 & 2.67 & 49.2 & 11.58 & 10.16 & 0.7\\
 &  & IPW & -0.289 & 2.94 & 59.5 & -4.58 & 1.96 & 54.7\\
 &  & Multiple imputation & -0.290 & 2.94 & 59.7 & -4.59 & 1.96 & 54.8\\
 &  & Li--Qin-type & -0.010 & 3.26 & 93.7 & -0.63 & 1.76 & 95.2\\
 &  & Proposed & -0.014 & 1.00 & 93.9 & -0.71 & 1.00 & 93.4\\
\addlinespace[3pt]
800 & 24 & Complete case & -0.315 & 3.13 & 40.9 & 11.05 & 9.61 & 0.9\\
 &  & IPW & -0.331 & 3.60 & 51.0 & -5.22 & 2.47 & 44.1\\
 &  & Multiple imputation & -0.331 & 3.60 & 50.7 & -5.22 & 2.48 & 43.9\\
 &  & Li--Qin-type & -0.010 & 3.26 & 93.7 & -0.63 & 1.82 & 95.2\\
 &  & Proposed & -0.015 & 1.00 & 94.0 & -0.86 & 1.00 & 94.2\\
\addlinespace[3pt]
1600 & 12 & Complete case & -0.284 & 5.24 & 21.7 & 11.47 & 17.72 & 0.0\\
 &  & IPW & -0.287 & 5.55 & 33.8 & -4.71 & 3.31 & 23.8\\
 &  & Multiple imputation & -0.286 & 5.54 & 33.8 & -4.72 & 3.31 & 23.1\\
 &  & Li--Qin-type & 0.014 & 3.42 & 94.3 & -0.23 & 1.62 & 94.6\\
 &  & Proposed & 0.000 & 1.00 & 95.2 & -0.46 & 1.00 & 93.2\\
\addlinespace[3pt]
1600 & 24 & Complete case & -0.312 & 6.22 & 15.1 & 10.96 & 17.72 & 0.0\\
 &  & IPW & -0.327 & 6.99 & 23.1 & -5.32 & 4.48 & 13.5\\
 &  & Multiple imputation & -0.327 & 6.99 & 22.9 & -5.33 & 4.49 & 13.0\\
 &  & Li--Qin-type & 0.014 & 3.42 & 94.3 & -0.23 & 1.77 & 94.6\\
 &  & Proposed & 0.000 & 1.00 & 95.4 & -0.53 & 1.00 & 93.7\\
\bottomrule\end{tabular}
\end{table}

The random stream for each complete sample is indexed by the common seed 56691426, sample size and replication number from 0 to 999. The archived estimates are keyed by sample size, recording mechanism, replication and method. For the two settings in Table~\ref{b:recording-comparison}, with the nuisance penalties removed from both likelihood fits, the proposed estimator still has the smallest MSE for both targets at every sample size.

\subsection{Design for varying missingness rates}\label{s:sim-design}
In a separate experiment, let $X\sim\mathrm{Bernoulli}(1/2)$ and let $T$ given $X=x$ have exponential rate $0.5\exp(\beta x)$, where $\beta=\log(1.6)$. Independently of $T$ given $X$, draw $C$ from a mixture of uniforms on $[0.005,0.01)$, $[0.01,0.95)$ and $[0.95,1]$ with probabilities $(0.30,0.35,0.35)$. Retain all event pairs and cohort statuses. For $0<m<1$, record $C$ among negatives with probability $\rho(c,x)=\{1+\exp[-(\alpha_0+5c-x)]\}^{-1}$, choosing $\alpha_0$ to attain $m=\Pr(M=0\mid\Delta=0)$. For $0<m<1$, we estimated the recording intercept and both slopes along with four censoring-mixture parameters and two event coefficients. We selected this generating law using expected information before simulating cohorts. The shortest-follow-up group contains 30\% of each stratum but accounts for only 0.54\% and 0.60\% of events at $X=0$ and $X=1$, respectively.

\subsection{Variance gains and finite-sample performance}\label{s:sim-all-results}
For each of $n=8000,32000$, we used 1000 independent cohorts and shared the complete draws and recording uniforms across rates. Table~\ref{s:variance-by-missingness} compares variance ratios for $\beta$ and the standardized risk $\psi=\{F_0(0.6)+F_1(0.6)\}/2$. When all censoring times of negatives are recorded by design, the proposed estimate equals the estimate from the usual right-censoring likelihood. When all are missing by design, it equals the benchmark.
\begin{table}[!htbp]\centering
\caption{Benchmark variance divided by proposed variance across missingness rates among negatives. Expected ratios use nuisance-adjusted information. Empirical ratios use 1000 replications at $n=32000$.}\label{s:variance-by-missingness}
\small\setlength{\tabcolsep}{3pt}
\begin{tabular}{lrrrrrrrr}\toprule
Missingness (\%) & 0 & 5 & 10 & 25 & 50 & 75 & 90 & 100\\\midrule
$\beta$, expected & 14.51 & 14.04 & 13.99 & 13.78 & 12.64 & 6.10 & 1.80 & 1.00\\
$\beta$, empirical & 13.88 & 13.02 & 13.24 & 13.52 & 12.33 & 5.82 & 1.85 & 1.00\\
$\psi$, expected & 13.87 & 11.46 & 11.21 & 10.14 & 6.15 & 1.66 & 1.20 & 1.00\\
$\psi$, empirical & 14.23 & 9.46 & 9.52 & 9.68 & 5.85 & 1.76 & 1.25 & 1.00\\
\bottomrule\end{tabular}
\end{table}

At $n=8000$ and 50\% missingness, the risk mean squared errors relative to the proposed estimator were 13.40 for complete case analysis, 5.38 for the benchmark and 1 for the proposed estimator. Their 95\% Wald intervals for risk covered in 0.1\%, 94.5\% and 94.1\% of replications, respectively. At 5\% missingness the risk mean squared error relative to the proposed estimator was 0.62 for complete case analysis. At that rate the expected risk variance ratio for the benchmark was 11.46, compared with 9.46 at $n=32000$ and 9.81 in 1000 additional replications at $n=512000$ (pointwise 95\% Monte Carlo interval 8.70--11.08).

\subsection{Numerical diagnostics}\label{s:sim-diagnostics}
At each interior rate, we fitted the recording logit with unrestricted coefficients using five starting values for the coefficient of $C$. The 12000 proposed fits met the saved convergence and interval-information criteria. Eleven of the 1000 benchmark fits at $n=8000$ failed the interval-information criterion. All point estimates enter the comparisons, and invalid intervals count as noncoverage. The replication files for the missingness-rate experiment give the calibrated intercepts, all point and interval summaries, paired Monte Carlo intervals and optimizer diagnostics.

\subsection{Recording-model and independent-censoring stress experiments}\label{s:stress}
We distinguish misspecification of the recording model for negatives from violation of conditional independent censoring. The event and censoring marginals are those in the missingness-rate experiment in Section~\ref{s:sim-design}. Targets are the standardized risk $\psi=\{F_0(0.6)+F_1(0.6)\}/2=0.320199$ and the regression coefficient $\beta=\log(1.6)$, where $F_x$ is the event-time distribution given $X=x$. In each setting we calibrate the population missingness rate among negatives to 50\%. We run 200 replications at each of $n=2000$ and $8000$ in each setting and obtain the optimization results from each starting value tried for the benchmark and proposed likelihoods. All methods estimate the event-time parameters, with the benchmark and proposed likelihoods also estimating the censoring distribution. The proposed method additionally estimates every recording coefficient. We use the same sandwich Wald construction across methods and count numerically invalid intervals as noncoverage.

In the reference setting, $T\perp C\mid X$ and the effective recording logit is $\alpha_0+5C-X$. In the quadratic-recording setting, we retain independent censoring and use
\[
 \operatorname{logit}\rho(C,X)=\alpha_0+5C-X+16(C-0.5)^2.
\]
Here $\operatorname{logit}(p)=\log\{p/(1-p)\}$. The initial fitted model omits the quadratic term. We also fit the expanded recording model with four unknown coefficients, including the coefficient of $(C-0.5)^2$. The recording intercepts in the reference and quadratic-recording settings are $-1.295357$ and $-3.968356$, respectively. In the dependent-times setting, conditionally on $X$, let $(Z_C,Z_T)$ be standard bivariate normal with correlation $r=0.35$, set $C=G_X^{-1}\{\Phi(Z_C)\}$ and $T=-\log\{1-\Phi(Z_T)\}/\{0.5(1.6)^X\}$, where $\Phi$ is the standard normal distribution function and $G_X^{-1}$ is the conditional quantile function. This construction preserves both marginal distributions while making the event and censoring times dependent. The effective recording logit remains linear with intercept $-1.576794$. The fitted likelihoods continue to assume conditional independence.

Table~\ref{s:stress-experiments} reports the coefficient and standardized risk results in all three settings.

\begin{table}[tbp]
\centering\small\setlength{\tabcolsep}{3pt}
\caption{Stress experiments with a 50\% missingness rate among negatives. Risk bias and root mean squared error (RMSE) are in percentage points; coefficient summaries are on the log-hazard-ratio scale. Coverage (\%) uses two-sided 95\% sandwich Wald intervals and counts numerically invalid intervals as noncoverage.}\label{s:stress-experiments}
\begin{tabular}{lllrrrrrr}\toprule
& & &\multicolumn{3}{c}{Standardized risk at 0.6}&\multicolumn{3}{c}{Coefficient}\\
$n$&Setting&Method&Bias&RMSE&Coverage&Bias&RMSE&Coverage\\\midrule
2000&Reference&Complete case&3.175&3.410&27.5&0.0702&0.1088&91.0\\
&&Li--Qin-type&-0.685&4.316&62.5&0.0130&0.3848&62.5\\
&&Proposed (linear)&-0.297&1.741&94.5&-0.0037&0.0892&97.0\\
\addlinespace
2000&Quadratic recording&Complete case&5.755&5.877&0.5&0.0494&0.1024&93.5\\
&&Li--Qin-type&0.001&4.542&65.5&0.0144&0.3697&66.0\\
&&Proposed (linear)&0.648&1.339&92.5&-0.0477&0.1057&91.5\\
&&Proposed (quadratic)&0.001&1.251&96.0&-0.0029&0.0929&96.5\\
\addlinespace
2000&Dependent times&Complete case&-4.822&4.946&0.5&0.1514&0.1784&70.0\\
&&Li--Qin-type&-4.479&5.683&69.5&-0.0263&0.3452&84.5\\
&&Proposed (linear)&-8.887&8.951&0.0&0.0426&0.1088&97.0\\
\addlinespace
\midrule
8000&Reference&Complete case&3.142&3.203&0.0&0.0724&0.0838&67.0\\
&&Li--Qin-type&-0.022&1.994&95.0&-0.0018&0.1584&96.0\\
&&Proposed (linear)&-0.108&0.879&94.5&0.0035&0.0449&97.0\\
\addlinespace
8000&Quadratic recording&Complete case&5.585&5.616&0.0&0.0550&0.0716&78.5\\
&&Li--Qin-type&-0.204&2.230&92.0&0.0011&0.1907&89.5\\
&&Proposed (linear)&0.502&0.748&89.0&-0.0432&0.0638&85.0\\
&&Proposed (quadratic)&-0.075&0.629&97.5&0.0019&0.0458&96.5\\
\addlinespace
8000&Dependent times&Complete case&-4.842&4.879&0.0&0.1471&0.1567&21.5\\
&&Li--Qin-type&-4.348&4.739&33.5&-0.0696&0.1710&92.5\\
&&Proposed (linear)&-8.883&8.906&0.0&0.0397&0.0679&87.5\\
\addlinespace
\bottomrule
\end{tabular}
\end{table}

At $n=8000$, the reference proposed estimator has risk bias $-0.108$ percentage points and coverage 94.5\%, close to the coverage of 94.1\% at the same missingness rate in Section~\ref{s:sim-all-results}. Under quadratic recording, its linear-logit version has risk bias 0.502 points and coefficient bias $-0.0432$. Estimating the additional recording coefficient reduces these biases to $-0.075$ points and 0.0019; the corresponding coverage is 97.5\% and 96.5\%. The Li--Qin-type estimator does not use the recording model, so its estimating likelihood remains correctly specified in this setting. Thus, a richer recording basis can retain the information on negatives while accommodating a curved recording probability.

The dependent-times setting changes a different assumption. At $n=8000$, the proposed risk bias is $-8.883$ points and the benchmark bias is $-4.348$ points. Retaining records or changing the recording link alone does not recover the product-law factorization used by either likelihood. These results separate the role of the recording model for negatives in efficiency-oriented likelihood estimation from the independent-censoring condition used for identification.

At $n=2000$, the short-follow-up component is weakly represented among positives, as in the missingness-rate experiment. The benchmark has numerically valid intervals in 128, 137 and 175 of the 200 replications in the reference, quadratic-recording and dependent-times settings, respectively. At $n=8000$, these counts are 199, 198 and 200. All proposed fits, including the quadratic extension, have valid intervals and pass the recorded score criterion. We retain every replication. The binomial Monte Carlo standard error of an estimated coverage is at most 3.54 percentage points; at a true coverage of 95\%, its binomial standard error for 200 replications is 1.54 points. The complete-missingness setting of the missingness-rate experiment supplies the zero-gain case, where the proposed and benchmark estimators coincide exactly.

\subsection{Fixed-time calibration experiment}\label{s:calibration-experiment}
In the calibration experiment, $F(t)=0.4t^{1.3}$ on $[0,1]$ and the remaining mass follows the distribution of one plus a unit-rate exponential variable. Independently, $C$ equals one with probability 0.4 and otherwise is uniform on $[0.5,1]$. The recording probability for a positive with $C=c$ is $0.45+0.35c$. At $s=0.5$ the estimator of $a=F(1)$ is $\widehat B(s)/\widehat R(s)$. We use the joint influence functions in Section~\ref{s:positive-early-calibration} to construct a 95\% interval on the logit scale and transform its endpoints back to the risk scale.

\section{Observation times and inference for the applications}\label{s:application-inference}

\subsection{Observation times and targets}\label{s:application-observation-times}
The additional applications in Section~\ref{sec:additional-applications} use the same five Weibull proportional hazards estimators and patient-level asymptotic covariance calculation as in Section~\ref{b:application}. Table~\ref{s:cohort-clocks} describes which records supply the time and event status in each application.

\begin{table}[tb]\centering\small
\caption{Observation times and targets for the three applications.}\label{s:cohort-clocks}
\begin{tabular}{@{}p{.15\linewidth}p{.26\linewidth}p{.28\linewidth}p{.21\linewidth}@{}}\toprule
Cohort & Time origin and event & Time unit, window and follow-up end & Target \\\midrule
Duke & Diagnosis to first local or distant recurrence & Years, capped at five. Last electronic medical record contact or death & Recurrence hazard ratios and five-year risk \\
Tocantins & Hospital admission to first intensive care unit admission & Days, capped at day 60. Discharge or in-hospital death & Admission hazard ratios and risk by the end of day 28 \\
PBCA-US & Diagnosis to death from any cause & Years, with no fixed cap. Last known follow-up for nondecedents & Mortality hazard ratios and five-year risk \\
\bottomrule
\end{tabular}
\end{table}

\subsection{Likelihood with an assessment category}\label{s:assessment-likelihood}
For a negative, let $B$ be an observed category of the lower bound on $C$. Let $J(c)$ index the censoring component containing $c$, including the single-point administrative component. Write $q_b(c,x)=\Pr(B=b\mid C=c,X=x,\Delta=0)$ and $r_b(c,x)=\Pr(M=1\mid B=b,C=c,X=x,\Delta=0)$. These conditional probabilities average over the future event time. With $dG_x(c)=g_x(c)d\nu(c)$ for the sum $\nu$ of Lebesgue measure on the continuous range and counting measure on atoms, the two contributions of negatives, with respect to their corresponding observed measures, are
\begin{align}
  \Delta=0,\ M=1,\ B=b &: \quad S_x(c)g_x(c)q_b(c,x)r_b(c,x),\label{s:assess-observed}\\
  \Delta=0,\ M=0,\ B=b &: \quad \int S_x(c)q_b(c,x)\{1-r_b(c,x)\}\,dG_x(c).\label{s:assess-missing}
\end{align}
Set $q_b(c,x)=0$ if $c$ is below the lower endpoint of category $b$. Then \eqref{s:assess-missing} automatically integrates only over censoring times compatible with the assessment category. Exact administrative recovery fixes $r_b=1$ in the terminal assessment category. Summing over $b$ and integrating out the timing information and $M$ gives $\int S_x(c)dG_x(c)$, the benchmark contribution. When $M_+\perp C\mid(\Delta=1,T,X)$ and the positive-recording parameters are variation-independent of the parameters in the remaining likelihood factors, the factor for $M_+$ may be omitted when estimating $(F,G)$ (Supplementary Section~\ref{s:positive-mar-proof}). Integrating over $B$ gives the effective recording probability $\rho(c,x)=\sum_b q_b(c,x)r_b(c,x)$ used in the main model. Proposition~\ref{new:profile-information} applies with the extra recording outcome now including $B$ and with the coefficients of $q_b$ and $r_b$ included in the nuisance score.

\subsection{Estimating equations and their covariance}
Let $O_i$ be the entire observed record for individual $i$. Write $\zeta_m=(\theta_m,\eta_m)$ for the parameters fitted by method $m$, where $\theta_m=(a_m,k_m,\beta_m)$ gives the log rate, log shape and regression coefficients of its Weibull model, and $\eta_m$ collects fitted nuisance parameters. Let $s_{\theta}(y,d,x)$ be the complete data score for $\theta$ with analysis time $y$ and status $d$. The complete case score is $s_\theta$ for an available analysis time and zero otherwise. A likelihood method uses the derivatives of its observed data log likelihood. For inverse probability weighting, let $A$ collect the regressors for recording among negatives, let $z(A)$ be their design vector including an intercept and let $\pi_\eta(A)=\operatorname{expit}\{z(A)^{\mathsf T}\eta\}$. Negatives for whom $\Pr(M=1\mid\Delta=0,A)=1$ by design have unit weight and contribute zero to the score for $\eta$. Otherwise the two contributions for a negative are $Ms_\theta(C,0,X)/\pi_\eta(A)$ and $z(A)\{M-\pi_\eta(A)\}$. Positives contribute their complete data score and have zero nuisance score.

For parametric multiple imputation, $Q_\eta(dc\mid A)$ models the conditional censoring time among negatives with recorded $C$, and the same conditional law is used for negatives with missing $C$ under missingness at random. A negative with missing $C$ contributes $\int s_\theta(c,0,X)dQ_\eta(c\mid A)$. The nuisance score is that for the conditional law fitted to the negatives with recorded $C$ at risk of missingness. All recorded analysis times contribute the complete data score. We solve the integrated score equation directly. Stacking the two scores propagates estimation of $Q_\eta$ and handles the analysis and imputation models as fitted, including when they are not congenial.

\noindent\textbf{Joint limit.}
For each method $m$, let $\psi_m$ be the per-patient score vector just defined, and suppose its expectation has an isolated interior root $\zeta_m^*$ with nonsingular
$A_m=-E\{\partial_{\zeta_m}\psi_m(O;\zeta_m^*)\}$.
Assume finite second moments, almost sure continuous differentiability near $\zeta_m^*$ with an integrable envelope for the Jacobian, and consistency of the chosen root. Then
\[
  \sqrt n(\widehat\zeta_m-\zeta_m^*)
  =n^{-1/2}\sum_{i=1}^n\phi_m(O_i)+o_p(1),
  \qquad \phi_m(O)=A_m^{-1}\psi_m(O;\zeta_m^*).
\]
The expansion holds jointly for the fixed number of methods. The covariance of the joint limiting distribution has $(m,l)$ block $A_m^{-1} E(\psi_m\psi_l^{\mathsf T}) A_l^{-\mathsf T}$. Replace the expectations and parameters by their empirical counterparts to estimate the covariance. Dividing its estimate by $n$ gives a first-order covariance estimate for the unscaled estimates.

Write $r_\theta(t,x)=1-S_\theta(t\mid x)$ and $R_m(t)=E\{r_{\theta_m^*}(t,X)\}$. The standardized risk is estimated by $\widehat R_m(t)=n^{-1}\sum_i r_{\widehat\theta_m}(t,X_i)$. Its influence function is
\[
  r_{\theta_m^*}(t,X)-R_m(t)
   +E\{\nabla_\theta r_{\theta_m^*}(t,X)\}^{\mathsf T}\phi_{m,\theta}(O),
\]
where $\phi_{m,\theta}$ is the event-model block of $\phi_m$. This expression accounts for estimating the distribution used to standardize. We apply the delta method to the log hazard ratio or the logit of the risk and back-transform the endpoints. For a contrast between two methods fitted to the same patients, subtract the two influence values for each patient before computing the variance.

\noindent\textbf{Proof.}
A mean-value expansion of the sample estimating equations about $\zeta_m^*$ yields the expression above because the sample derivative converges by a local uniform law of large numbers and $\widehat\zeta_m\to\zeta_m^*$. The multivariate central limit theorem for the stacked patient contributions gives the off-diagonal covariance blocks. Expanding the sample average of $r_{\widehat\theta_m}$ about $\theta_m^*$ gives the direct empirical term and the term from estimating $\theta_m$. The laws of large numbers for the moment and derivative matrices yield consistency of the sandwich estimates. If method $m$ is correctly specified and its observation assumptions hold, the expectation of $\psi_m$ has a root at which $\theta_m$ equals the common event parameter. At a misspecified working model, the same expansion describes its limiting estimating-equation target. For example, the target of complete case analysis can differ when analysis-time availability is selective.

\subsection{Regularity of the likelihood fits}\label{s:application-regularity}
Assume bounded covariate support as in Theorem~\ref{new:verified-inference}. For Duke, the conditional mixture law for $C$ is identified from the recorded event pairs and the event times of all positives under missingness at random given recurrence time and covariates, with $\Pr(M_+=1\mid\Delta=1,T,X)>0$ almost surely among positives. Given $T=t$, $\Delta=1$, and $X=x$, the recorded pairs give $G_x$ restricted to $[t,5]$ and renormalized. As $t$ decreases to zero, these restrictions give $G_x$. The subdistribution of all observed recurrences then identifies $dF_x(t)$ for $t\le5$ by division by $\Pr(C\ge t\mid X=x)$. The corresponding score derivative argument uses the limit at zero in the same way. A direction with zero score for all recorded pairs leaves the conditional tail laws fixed at first order. It therefore leaves $G_x$ fixed. Leaving the recurrence subdistribution fixed then leaves $F_x$ fixed on $(0,5]$. Full-rank covariate designs identify the Weibull and censoring regression parameters.

For the assessment and recording coefficients, once $F_x$ and $G_x$ are fixed, the recorded-negative subdensities determine $q_b(c,x)r_b(c,x)$ on each admissible component. In the Duke specifications in Section~\ref{s:duke-models}, $q_b$ is constant within each component and independent of $x$, and $r_b$ is logistic in age and the other baseline covariates, apart from deterministic administrative recovery. In the earliest component the lowest assessment category is certain. Its exact records identify the age and other covariate slopes in the recording logit. In other admissible cells, two distinct age values at fixed values of the other covariates, with a nonzero recording slope, identify the multiplicative assessment probability and the logit intercept from their product. For the local rank argument, it suffices to have three distinct age values for each binary pattern needed by the design. Then a zero derivative of $\log(q_b r_b)$ gives
$u\{1+\exp(v_0+v_1z)\}+w_0+w_1z=0$ at those age values $z$, with $v_1\ne0$. If $u\ne0$, this function is strictly convex or strictly concave and cannot vanish at three distinct points. Hence $u=w_0=w_1=0$. Variation in the admissible bins and the baseline design gives zero directions for the two remaining coefficient blocks. In the finite-dimensional model this establishes positive information at an identified interior parameter with these rank conditions. Structural zeros and the administrative rule are fixed support restrictions. On a compact neighborhood of an interior model the scores of the finite mixtures are bounded by constants times $1+|\log T|^r$ for finite integers $r$. Near zero, the density of $T$ among positives is bounded by a constant times $t^{a_0-1}$ for some $a_0>0$, giving the required integrability. On a compact parameter set with a uniquely maximized population likelihood, a uniform law of large numbers yields consistency. These arguments use fixed grids and model dimensions.

For Tocantins, the recorded pairs on admission day, under missingness at random given the grouped event day and covariates, with positive probability of recording the exit day almost surely among positives, determine the exit-day distribution because every exit day is admissible for these events. Dividing the event subdistribution on each day by the probability of follow-up through that day recovers the event-day probabilities. The Weibull coefficients are identified by variation across days and a full-rank design. Given the event and censoring distributions, the probabilities $\Pr(\Delta=0,M=1,C=c\mid X=x)$ identify the logistic recording probabilities. On the finite day grid the likelihood and derivative bounds follow directly for an interior parameter.

For PBCA-US, conditional on covariates, independent Weibull times with common shape $k$ and rates $\lambda_T$ and $\lambda_C$ give event probability $\lambda_T/(\lambda_T+\lambda_C)$ and a Weibull distribution for $T$ among positives with shape $k$ and rate $\lambda_T+\lambda_C$. The cohort status and event times of positives therefore recover both rates and the shape. The recorded-negative subdensity supplies the logistic probability of exact recording once those parameters are identified, with variation across censoring times and covariates providing rank. Near zero, the complete model's log-time moments are finite, and in the upper tail the Weibull law has all positive moments. Logit derivatives contribute bounded factors times powers of log time. Observed data scores are conditional expectations of the complete data scores, including over the missing times, so the same moments suffice for fixed-dimensional likelihood inference under the interior and rank assumptions. Supplementary Sections~\ref{s:duke-details} and~\ref{sec:additional-applications} specify the three imputation laws.

\section{Duke follow-up fields and fitted-model checks}\label{s:duke-details}

We use the clinical workbook archived with the Duke Breast Cancer MRI collection \citep{supp-Saha2018,supp-Duke2021}. The source dictionary dates recurrence from pathological confirmation or, without pathology, from supporting imaging. It defines last follow-up as the last electronic medical record (EMR) contact or death, with days measured from diagnosis. We use the absence of a recorded recurrence to assign negative status through that follow-up end. This treats the EMR window as the recurrence-ascertainment window. The separate assessment dates specify when absence of recurrence was explicitly assessed and can precede the last contact. The public fields establish the ordering of the two dates. Ascertainment between them is an assumption of the analysis. In all three cases where the aggregate recurrence flag conflicts with an exact recurrence date, we use the exact date. Among records with both recorded last contact and a separate death time, the two times agree in all 36 cases in the source workbook. Using the separate death-time field, we recover the uncapped follow-up end $C_{\rm raw}$ for 17 positives and five negatives. The censoring time used in the analysis is $C=\min(C_{\rm raw},5)$. We start with 922 records and exclude 29 with metastasis at diagnosis, two with unascertained recurrence status and one negative with zero recorded follow-up.

The workbook records local and distant recurrence-free assessment times separately. Let $L$ be the last available assessment time, in years since diagnosis. Where both $L$ and $C_{\rm raw}$ are available, the observed dates satisfy $L\le C_{\rm raw}$. Given this ordering, the capped last assessment time $L_5=\min(L,5)$ is a lower bound on $C$, and $C=L_5=5$ whenever $L\ge5$. This resolves three additional censoring times of positives and 39 additional censoring times of negatives. For the 191 negatives with missing exact $C$ after reconciliation, both assessment times agree and $L_5=L<5$. An assessment before year five does not by itself determine $C$. Four patients with a first recurrence after year five contribute as negatives with capped censoring time five. Table~\ref{s:duke-flow} shows the effect of each recovery rule on the missing-time counts.

\begin{table}[tb]\centering\small
\caption{Duke five-year analysis cohort. Each row shows how many positives and negatives still lack an exact censoring time when the sources up to that row are used.}\label{s:duke-flow}
\begin{tabular}{lrr}\toprule
Source fields used&Positives ($n=83$)&Negatives ($n=807$)\\\midrule
Last EMR contact or death&27&235\\
Also use separately recorded death time&10&230\\
Also use assessments at or after year five&7&191\\
\bottomrule
\end{tabular}
\end{table}

\subsection{Event, censoring and recording models}\label{s:duke-models}
We use the four covariates in Section~\ref{b:application}, with age centred at 50 years and measured in decades. In both likelihoods, write $G_x$ as a mixture of uniform distributions on $[0,3)$, $[3,4)$ and $[4,5)$ and an atom at five years. Index these components by $j=0,1,2,3$. The mixture probabilities follow a multinomial logit model with the atom as the reference component, and the three continuous components have separate intercepts but share the coefficients of the four covariates. The probability that $C=5$ can therefore depend on the covariates, whereas the ratios between the probabilities of the three continuous components are the same for all covariate values.

For each negative, let $L_5=\min(L,5)$, taking zero when the two assessment dates are unavailable. Let $B=0,1,2,3$ index the category of $L_5$ using the same intervals and terminal point. The proposed fit uses the model
\[
 q_{bj}=\frac{1(b\le j)\exp\{\lambda_b+\kappa 1(b=j)\}}
                  {\sum_{v=0}^j\exp\{\lambda_v+\kappa 1(v=j)\}},\qquad \lambda_0=0 .
\]
It assigns separate log weights $\lambda_b$ to assessment categories and adds $\kappa$ when the assessment category matches the censoring component ($b=j$). For $b<3$, put
\[
 r_b(c,x)=\operatorname{expit}\{\alpha_0+\alpha_C s_j+\alpha_X^{\mathsf T}x+\alpha_B b/2\},
 \qquad s_j\in\{0.3,0.7,0.9,1\},\quad j=J(c).
\]
Here $s_j$ is the interval midpoint or the atom, in units of five years. When $b=3$, the capped time is five and $r_3=1$. Equations~\eqref{s:assess-observed}--\eqref{s:assess-missing} yield the contributions of negatives to the observed data likelihood. The benchmark uses the same mixture model for $G_x$ and integrates the entire contribution of negatives. Among positives, the fitted likelihood assumes missingness at random given the recurrence time and the four covariates. For sensitivity, we fit a logistic recording model for the seven missing and 76 recorded censoring times of positives, using the same covariates, recurrence time $t/5$ and offset $\delta c/5$. We integrate the corresponding nonrecording probability for missing censoring times of positives. The two fixed values are $\delta=\pm\log 2$.

The benchmark and proposed models have 13 and 24 coefficients. We maximize the unpenalized likelihood from multiple starts, using 36 Gauss--Legendre points per continuous interval, and compute a full patient-level sandwich. At the Duke solution the smallest censoring mixture probability is 0.154 and the stochastic recording probabilities of negatives lie between 0.297 and 0.908 across the censoring components compatible with their observed assessment category. The maximum absolute component of the summed score for the proposed fit is $1.4\times10^{-5}$ and the smallest eigenvalue of its observed negative Hessian is 0.307 in the fitting coordinates. Increasing the integration order from 36 to 72 changes neither the hazard ratios nor the five-year risk at the reported precision.

For inverse probability weighting and the imputation comparison, $A$ in Section~\ref{s:application-inference} consists of the four covariates, $L_5/5$ and its square. Negatives with $L_5=5$ have an exact end time. Among the other negatives, the imputation distribution has masses at $L_5$ and five years and a beta distribution rescaled to the interval $(L_5,5)$, with a multinomial logit in $A$ for the three weights. If $L_5=0$ the mass at zero is omitted. The two beta shapes are estimated from the observed interior times and shared across covariates. The complete data score is integrated against this distribution. Both methods fit the recording or imputation nuisance model and then use the joint derivative described in Section~\ref{s:application-inference}.

The likelihood-ratio profile for the oestrogen receptor (ER) hazard ratio gives 95\% limits of 1.45 and 4.15 for the benchmark, and 1.25 and 3.07 for the proposed fit. The profile re-estimates every nuisance coefficient at each candidate. Table~\ref{b:duke-results} reports the sandwich intervals.

\subsection{Assessment checks and sensitivity}
For a threshold $u<5$, the fitted expected number of negatives with missing $C$ and $C>u$ is
\[
 \sum_{i=1}^{890}\int_{(u,5]} S_{X_i}(c)\left\{\sum_b q_b(c,X_i)\bigl(1-r_b(c,X_i)\bigr)\right\}dG_{X_i}(c).
\]
Among negatives with missing $C$, the number with $L_5>u$ gives a lower bound on the realized number. Table~\ref{s:duke-lower} shows the check. In the main fit, the grid for the censoring-time distribution and the assessment categories has cutpoints at three and four years. On this grid the fit assigns fewer missing times beyond 3.5 years than suggested by the exact last assessment times. Moving the first cut from 3 to 3.5 years gives fitted counts of 158.9 and 133.3 beyond 3.5 and 4 years, respectively, and changes the five-year risk estimate from 12.9\% to 12.6\% (Tables~\ref{s:duke-lower} and~\ref{s:duke-calibrated}). For negatives with missing $C$, the observed counts in the three assessment categories below five are $30,57,104$, and the fitted counts are $37.0,49.3,101.1$. The model uses the assessment categories. Comparisons at other thresholds check information left within a category.

\begin{table}[tb]\centering\small
\setlength{\tabcolsep}{3pt}
\caption{Observed lower-bound counts and fitted counts of missing follow-up ends of negatives beyond each threshold.}\label{s:duke-lower}
\begin{tabular}{@{}rrrr@{}}\toprule
 & & \multicolumn{2}{c}{Fitted count}\\
\cmidrule(lr){3-4}
Years & Observed lower-bound count & Main fit & First cut at 3.5 years\\\midrule
1 & 180 & 177.4 & 177.5\\
2 & 164 & 167.6 & 169.9\\
3 & 161 & 158.1 & 162.5\\
3.5 & 153 & 135.2 & 158.9\\
4 & 104 & 112.8 & 133.3\\
4.5 & 45 & 68.6 & 87.3\\
\bottomrule
\end{tabular}
\end{table}

\begin{table}[tb]\centering\small
\setlength{\tabcolsep}{3pt}
\caption{Duke sensitivity fits. Intervals are asymptotic 95\% confidence intervals. The first grid cut is at year 3 except where shown.}\label{s:duke-calibrated}
\begin{tabular}{@{}lccc@{}}\toprule
Specification & ER negative & Suspicious nodes & Five-year risk (\%)\\\midrule
Main fit & 1.97 (1.23, 3.15) & 2.32 (1.47, 3.65) & 12.9 (10.4, 15.8)\\
Annual intervals & 1.92 (1.19, 3.08) & 2.32 (1.47, 3.65) & 12.3 (9.9, 15.2)\\
First cut at 3.5 years & 1.95 (1.22, 3.13) & 2.31 (1.47, 3.65) & 12.6 (10.2, 15.5)\\
Adjacent assessment term & 1.97 (1.23, 3.15) & 2.32 (1.47, 3.65) & 12.9 (10.5, 15.8)\\
Censoring slope by time & 1.97 (1.23, 3.16) & 2.32 (1.48, 3.66) & 12.9 (10.4, 15.8)\\
Event recording $\delta=-\log 2$ & 1.97 (1.23, 3.15) & 2.32 (1.47, 3.65) & 12.9 (10.4, 15.8)\\
Event recording $\delta=\log 2$ & 1.97 (1.23, 3.15) & 2.32 (1.47, 3.65) & 12.9 (10.4, 15.8)\\
\bottomrule
\end{tabular}
\end{table}

In an unconstrained fit with separate one-year component logits and without the early assessment fields, the same data give about 15 missing censoring times beyond year four. Penalized curvature was weak for that fit. Calibrating that earlier specification to the observed tail counts gave ER hazard ratios of 2.41 using the counts as lower bounds and 2.37 allowing a shortfall of ten patients. The coarsened observation likelihood above incorporates the assessments through probabilities with fixed support. Table~\ref{s:duke-calibrated} gives its regular fits and corresponding intervals.

\begin{figure}[tb]
\centering
\includegraphics[width=.77\linewidth]{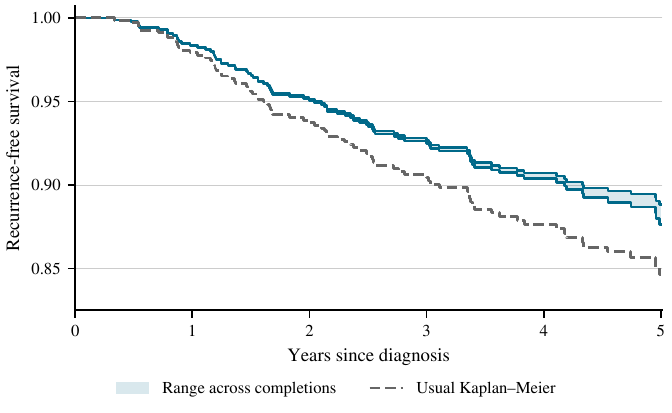}
\caption{Unadjusted Duke Kaplan--Meier curves over completions of negatives' missing censoring times satisfying the observed lower bounds.}\label{s:duke-km-envelope}
\end{figure}

For an unadjusted check, complete each missing censoring time of a negative either at that negative's last assessment time or at five years, with the event times and recorded censoring times held fixed. Later completion enlarges the recurrence risk sets. The two completed data Kaplan--Meier curves therefore bound the curve for any completion satisfying the observed lower bounds in this cohort (Figure~\ref{s:duke-km-envelope}).

\subsection{Checks against the recorded follow-up patterns}\label{s:duke-pattern-checks}

For a time set $A$, the model predicts $\sum_i\int_A F_{X_i}(c)\,dG_{X_i}(c)$ positives and $\sum_i\int_A S_{X_i}(c)\,dG_{X_i}(c)$ negatives with follow-up ending in $A$. Write $g_i(\theta)$ for patient $i$'s model probability and $Y_i$ for the indicator that an exact record establishes the pattern. Table~\ref{b:duke-record-checks} reports the fitted count minus the observed minimum, $\sum_i\{g_i(\widehat\theta)-Y_i\}$. Its pointwise intervals use the variance of $g_i-Y_i$ and the influence of fitting the same patients. Specifically, the influence function for the mean gap is the centred $g_i-Y_i$ plus $\{E\nabla_\theta g_i\}^{\mathsf T}\varphi_{\theta,i}$, where $\varphi_{\theta,i}$ is the patient-level influence function for the fitted coefficients. We multiply the limits for the mean by 890. The reported intervals describe two exploratory contrasts.

Recurrence times and exact follow-up dates place the number of recurrence patients with follow-up ending before year three between 35 and 38. All seven recurrence patients whose end dates were missing had an assessment after year three, so the count in this cohort was 35. Among the 76 with a known end date, the observed counts for $[0,3),[3,4),[4,5),\{5\}$ are 35, 14, 8 and 19. Given each patient's recurrence time $T$ and covariates, the fitted censoring distribution is $G_X$ restricted to $[T,5]$ and normalized, under conditional independence and missingness at random among positives. Summing gives benchmark expectations of 35.34, 13.01, 7.58 and 20.07 and proposed expectations of 8.26, 14.90, 19.81 and 33.03. Using all available assessments, we count between 206 and 236 patients with $C<3$ in the full cohort. The two fits give 704.39 and 230.09, respectively.

We also applied the inequality in Supplementary Section~\ref{s:compatibility-proof} to the expected number of positives with a recorded $C<3$. Let $D_i$ indicate evidence for $C_i\ge3$ from an exact time, an event time or the last assessment time of a negative. The count of exact censoring times of positives below three years is 35. Its upper bound in expectation, estimated by $\sum_i \widehat F_{X_i}(3)(1-D_i)$, is 43.68 under the benchmark and 19.80 under the proposed fit. For the latter, the observed count minus this upper bound is 15.20 patients (pointwise 95\% interval 7.65, 22.76). When assessments are omitted from $D_i$, the difference is 5.11 ($-1.95$, 12.17). This check depends on the fitted event distribution and conditional independence, and applies across censoring distributions.

The contrast between the fitted five-year risks is sensitive to the grid. Moving the first cut to 3.5 years gives benchmark and proposed risks of 29.67\% and 12.62\%, respectively. Annual intervals give 59.67\% and 12.32\%. An exploratory fit retaining assessment categories as the only information on negatives beyond status gives 13.78\% from each of five starts. An assessment coefficient reached the numerical upper limit of 24 and the smallest eigenvalue of the observed information was within $10^{-10}$ of zero. We report this fit as a point estimate. With a piecewise exponential baseline event hazard split at three years and the original censoring and recording models, the two risks were 27.04\% (18.59, 37.56) and 12.25\% (9.91, 15.07). The benchmark still predicted 78.51 negatives at five years and the proposed fit predicted 8.81 recurrence patients with $C<3$.

For a comparison at the same assessment resolution, we refitted weighting and imputation with the categories used by the proposed model. Both fits used indicators for last assessment times in $[3,4)$ and $[4,5)$ among patients below the five-year endpoint. The imputation model has an atom at five and a beta density above the lower endpoint of the assessment category. Exact times among patients in the categories below five never equalled a cutpoint at three or four years. Fitted risks were 12.71\% (10.30, 15.59) for weighting and 12.84\% (10.43, 15.72) for imputation. In the simulation described in Section~\ref{b:duke-calibration}, the paired risk differences reported in Section~\ref{b:application} had mean $-0.16$ and standard deviation 1.05 percentage points.

As a sensitivity analysis, we also fitted Cox models for recurrence, as in \citet{supp-Mohebbi2025,supp-Mazurowski2019}. For oestrogen receptor negative versus positive patients, the hazard ratios were 1.87 with complete case analysis, 1.73 with inverse probability weighting and 1.96 with predictive-mean-matching imputation \citep{supp-MorrisWhiteRoyston2014}. Augmented inverse probability weighting \citep{supp-BangRobins2005} in the Weibull model gave 1.95 (95\% patient-bootstrap interval 1.21, 3.21).

\subsection{Expected information at the Duke fitted distribution}\label{s:duke-common-information}
We evaluate the reduced and augmented information at the full Duke fit in Table~\ref{b:duke-results}, using the empirical covariate distribution and probability $76/83$ of recording the censoring time of a positive as in the simulation described in Section~\ref{b:duke-calibration}. The reduced observation retains the same positive records as the augmented observation. The latter adds the negative recording indicator, any exact time and the assessment category, including deterministic administrative recovery in the terminal assessment category. The following entries are variance bounds for $\sqrt n$ times estimation error.
\begin{center}
\small\setlength{\tabcolsep}{4pt}\begin{tabular}{@{}lrr@{}}
\toprule
Negative records and model & Log ER hazard ratio & Five-year risk\\
\midrule
Discarded & 52.5385 & 0.26972\\
Retained, both sets of coefficients known & 47.2585 & 0.16562\\
Retained, both sets of coefficients estimated & 47.2620 & 0.16808\\
\bottomrule
\end{tabular}
\end{center}
For each covariate profile we integrated the outer products of the conditional scores. Given the event time of a positive and the censoring interval, the exact censoring time has a parameter-free truncated uniform law within a continuous component. For negatives with recorded $C$, we integrated the score outer products against the recorded subdistribution for each assessment category. For missing $C$, we first integrated the joint mass over compatible censoring times within each category and then formed the score outer product from that mass. Using 32 and 64 Gauss--Legendre nodes per interval gave the same displayed bounds. We averaged the information over covariates before inversion and added the common covariate-distribution variance $0.00531$ to the risk bounds. With the recording and assessment coefficients estimated, the ratio of the variance bound under the augmented observation to that under the reduced observation is 0.900 for the log hazard ratio and 0.623 for the risk. These are predictions under a single fitted law. Table~\ref{b:duke-results} reports sandwich uncertainty evaluated at each method's own fit.

\section{Additional applications}\label{sec:additional-applications}

\subsection{Time from hospital admission to intensive care in Tocantins}\label{sec:app-sivep}
SIVEP-Gripe, Brazil's severe acute respiratory infection surveillance system, records hospital admission, intensive care unit (ICU) admission and hospital exit dates. \citet{supp-Ranzani2021} used these data to describe ICU use and in-hospital mortality, and \citet{supp-Brizzi2022} studied geographic variation in mortality. We use the 23 March 2026 release of the 2020 notification file \citep{supp-SIVEP2020release} for hospitalized patients classified as having COVID-19 in Tocantins. The time scale begins on the day of hospital admission, counted as day 0, and ends at the close of day 60. We use event-day probabilities, including the admission day, and place censoring at the end of its recorded day. Age at admission is measured per decade.

Of 3,060 eligible notifications, 224 lacked a definitive ICU indicator and 25 with an ICU admission indicator lacked the ICU admission day. In the resulting cohort of 2,811 people, 670 had an ICU admission within the window. Exit day was missing for 64 with an ICU admission and 475 without one. Complete case analysis used 2,336 records with an analysis time. Both likelihoods use all 2,811 records and assume that exit-day recording among ICU patients is missing at random given age, sex and ICU admission day. The conditional exit-day distribution is a mixture of discrete uniforms over five intervals and an atom at day 60. For each continuous-time interval rounded to calendar days, its logit weight relative to the atom has an interval-specific intercept, common age and sex effects and age and sex effects linear in the interval midpoint. The recording logit in the proposed model is linear in age, sex and censoring-component midpoint, using the endpoint for the atom. Weighting uses a recording logit in age and sex. The imputation distribution is a mixture of discrete uniform components with multinomial-logit weights in age and sex, fitted to recorded exit days of negatives.

\begin{table}[tb]\centering\small
\setlength{\tabcolsep}{3pt}
\caption{Tocantins hazard ratios for ICU admission and standardized risk by the end of day 28 (\%). Parentheses give asymptotic 95\% confidence intervals. IPW, inverse probability weighting.}\label{tab:app-sivep-hr}
\begin{tabular}{@{}lccc@{}}\toprule
Method & \shortstack{Age at admission\\per 10 yr} & Male versus female & Risk\\\midrule
Complete case & 1.17 (1.12, 1.21) & 1.08 (0.92, 1.27) & 36.5 (34.1, 39.1)\\
IPW & 1.17 (1.13, 1.22) & 1.14 (0.97, 1.34) & 30.7 (28.6, 32.9)\\
Multiple imputation & 1.19 (1.14, 1.24) & 1.15 (0.98, 1.34) & 30.6 (28.5, 32.8)\\
Li--Qin-type & 1.21 (1.16, 1.26) & 1.16 (0.98, 1.36) & 28.3 (26.4, 30.4)\\
Proposed & 1.19 (1.14, 1.24) & 1.15 (0.98, 1.35) & 29.4 (27.4, 31.5)\\
\bottomrule
\end{tabular}
\end{table}

The estimated ICU admission hazard rises with age across all five fits (Table~\ref{tab:app-sivep-hr}). The proposed hazard ratio is 1.19 (1.14, 1.24) per decade. The male--female association is less precisely estimated. Of the 475 patients without an ICU admission whose exit day was missing, 404 also lacked a hospital outcome code. In this negative stratum there are no recorded exit dates with a missing hospital outcome code. At a given age and sex, weighting and imputation therefore rely on exit dates from patients with a recorded outcome code to represent patients whose outcome code is missing.

\begin{figure}[tb]\centering
\includegraphics[width=.79\linewidth]{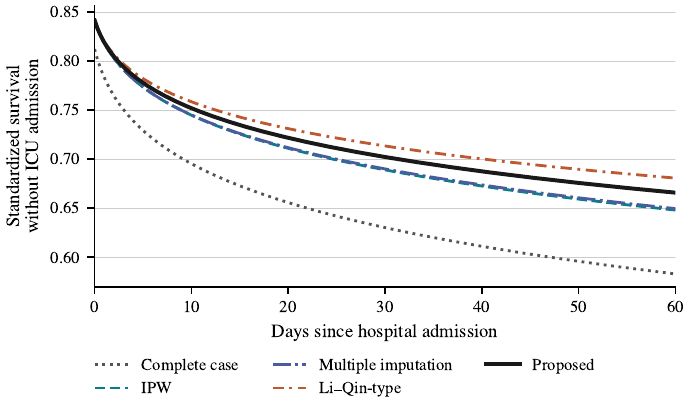}
\caption{Standardized survival without ICU admission in Tocantins. Daily estimates are standardized to age and sex in the 2,811 records.}\label{fig:app-sivep-curves}
\end{figure}

The fitted risks and survival curves (Figure~\ref{fig:app-sivep-curves}) treat exit before ICU admission as censoring and assume conditional independence of the modelled times. In-hospital ICU use can also be described with discharge and death as competing events. For comparison, the Aalen--Johansen estimate of ICU admission by the end of day 28 is 28.51\% in the 2,336 records with an observed analysis time. This describes the time-complete subcohort. Using the same proposed model conditional on age and sex, we estimated the risk of ICU admission by the end of day 28 as 29.4\% in Tocantins and 34.3\% after adding patients with a recorded hospital outcome from four other municipalities (4,541 patients in all).

\subsection{Time from diagnosis to death in PBCA-US}\label{sec:app-pbca}
We use the Pediatric Brain Cancer project from the United States (PBCA-US) in the International Cancer Genome Consortium (ICGC) donor data distributed through the University of California Santa Cruz Xena hub. The release~28 donor file \citep{supp-ICGCR28} gives vital status for 170 patients, including 35 deaths with recorded death times. Among the 135 patients recorded alive, 40 have usable follow-up. We model time from primary diagnosis to death from any cause, with age per five years and sex as covariates. \citet{supp-Rigotti2025} studied somatic cohesin variants in this project. They report 290 patients in the PBCA-US project in ICGC release~28. Our counts use the 171 PBCA-US donors in the donor file for the same release.

The two likelihood methods specify independent Weibull death and censoring times conditional on age and sex, with a common shape and separate rate regressions. This restriction identifies both rates from the cohort status and the death times even though all censoring times among decedents are latent (Section~\ref{s:application-regularity}). The proposed method also uses the 40 observed censoring times of negatives and fits a recording logit linear in log censoring time, age and sex. Weighting allows the recording probability to depend on age and sex. Multiple imputation uses a normal model for the log of the recorded censoring time among nondecedents, regressed on the same covariates. The conditional moment of the imputed Weibull score is evaluated analytically. Doubling the quadrature order for the proposed likelihood changes neither reported hazard ratio at the displayed precision.

\begin{table}[tb]\centering\small
\setlength{\tabcolsep}{3pt}
\caption{PBCA-US hazard ratios for death and five-year standardized risk (\%). Parentheses give asymptotic 95\% confidence intervals. IPW, inverse probability weighting.}\label{tab:app-pbca-hr}
\begin{tabular}{@{}lccc@{}}\toprule
Method & \shortstack{Age at diagnosis\\per 5 yr} & Male versus female & Risk\\\midrule
Complete case & 1.10 (0.85, 1.43) & 0.96 (0.46, 1.98) & 45.6 (34.4, 57.3)\\
IPW & 1.00 (0.73, 1.36) & 0.69 (0.31, 1.56) & 22.5 (16.0, 30.7)\\
Multiple imputation & 1.09 (0.77, 1.54) & 0.62 (0.28, 1.37) & 21.6 (15.5, 29.3)\\
Li--Qin-type & 0.88 (0.62, 1.26) & 1.91 (0.67, 5.47) & 31.3 (21.0, 43.9)\\
Proposed & 1.05 (0.77, 1.41) & 0.81 (0.37, 1.76) & 24.3 (16.6, 34.2)\\
\bottomrule
\end{tabular}
\end{table}

\begin{figure}[!htbp]\centering
\includegraphics[width=.79\linewidth]{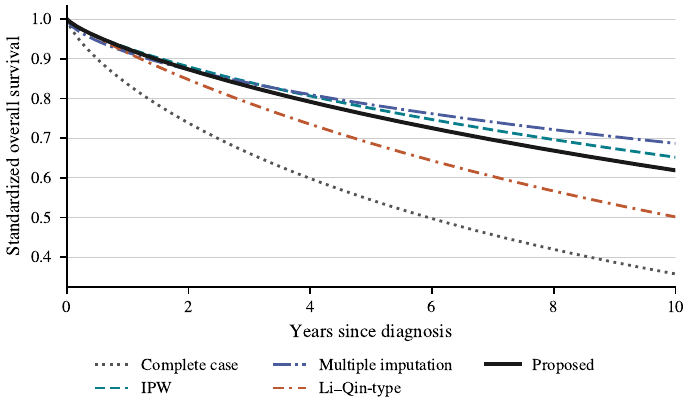}
\caption{Standardized overall survival in PBCA-US. Curves are standardized to age and sex in all 170 records.}\label{fig:app-pbca-curves}
\end{figure}

Under the common-shape restriction, the proposed age and male hazard ratios are 1.05 (0.77, 1.41) and 0.81 (0.37, 1.76) (Table~\ref{tab:app-pbca-hr}). Accounting for the missing times changes the estimated five-year mortality risk across the fits (Figure~\ref{fig:app-pbca-curves}), with substantial uncertainty in this cohort of 35 deaths. Recorded ages at diagnosis and last follow-up coincide for all 95 nondecedents with missing times and nine of the 40 with observed times. In the latter group, median follow-up is 66 days with coinciding ages and 1,383 days otherwise. The 95 missing censoring times must therefore be represented by only nine observed nondecedents if donors are restricted to patients with coinciding ages. For the weighting sensitivity analysis, we fitted the recording model to the 104 nondecedents with matching ages. All 31 nondecedents with different ages had a recorded follow-up time. Assuming complete recording in this group gave an effective sample size of 13.5 among nondecedents and a male-to-female mortality hazard ratio of 0.90 (0.42, 1.91). Fixing the recording probability for this group at 0.95 or 0.90 gave hazard ratios of 0.89 (0.42, 1.89) and 0.88 (0.41, 1.87), respectively. Each 95\% confidence interval treats the specified recording probability as fixed. Including the age-match indicator in the lognormal imputation model gave a hazard ratio of 0.92 (0.43, 1.97).

\FloatBarrier

\end{document}